%% file: main.tex
\documentclass[fleqn,usenatbib]{mnras}

\usepackage{newtxtext,newtxmath}

\usepackage[T1]{fontenc}

\DeclareRobustCommand{\VAN}[3]{#2}
\let\VANthebibliography\thebibliography
\def\thebibliography{\DeclareRobustCommand{\VAN}[3]{##3}\VANthebibliography}

\newcommand{\MgII}{Mg\,\textsc{ii}}
\newcommand{\MgI}{Mg\,\textsc{i}}
\newcommand{\FeII}{Fe\,\textsc{ii}}
\newcommand{\CIV}{C\,\textsc{iv}}
\newcommand{\CaII}{Ca\,\textsc{ii}}
\newcommand{\NaI}{Na\,\textsc{i}}
\newcommand{\AlII}{Al\,\textsc{ii}}
\newcommand{\AlIII}{Al\,\textsc{iii}}

\newcommand{\kms}{km\,s$^{-1}$}
\newcommand{\rp}{r_p}
\newcommand{\Wo}{\langle W_0\rangle}

\newcommand{\ra}{$\rightarrow$}

\DeclareRobustCommand{\Boryana}[1]{#1}
\makeatletter
\newcommand{\inlinetable}[1]{\begingroup\renewenvironment{table}{\def\@captype{table}}{}\input{#1}\endgroup}
\makeatother

\input{injection_macros}
\input{numbers}

\usepackage{graphicx}	
\usepackage{amsmath}	

\title[CGM metals toward galaxies and quasars]{Stacked circumgalactic metal absorption around DESI galaxies seen through background galaxies and quasars}

\author[Anand \& Hadzhiyska]{
Abhijeet Anand$^{1,2}$\thanks{E-mail: abhijeet.anand@iucaa.in},
Boryana Hadzhiyska$^{3,4}$\thanks{E-mail: boryanah@alumni.princeton.edu}
\\
$^{1}$Inter-University Centre for Astronomy \& Astrophysics, Post Bag 4, Ganeshkhind, Pune 411007, India\\
$^{2}$Lawrence Berkeley National Laboratory, 1 Cyclotron Road, Berkeley, CA 94720, USA \\
$^{3}$Institute of Astronomy, University of Cambridge, Madingley Road, Cambridge CB3 0HA, UK\\
$^{4}$Kavli Institute for Cosmology, University of Cambridge, Madingley Road, Cambridge CB3 0HA, UK \\
}

\date{Accepted XXX. Received YYY; in original form ZZZ}

\pubyear{\the\year{}}

\begin{document}
\label{firstpage}
\pagerange{\pageref{firstpage}--\pageref{lastpage}}
\maketitle

\begin{abstract}
We present the first measurement of circumgalactic metal absorption using DESI galaxy spectra as background sources. We stack
$1.8\times10^{6}$ background galaxy and quasar spectra from DESI Data Release~1 in the rest frames of $1.0\times10^{6}$ foreground luminous red
galaxies (LRGs), emission-line galaxies (ELGs) and bright galaxies. With $2.0\times10^{5}$ LRG--galaxy pairs we detect Mg\,\textsc{ii} around LRGs at
$15\sigma$, with an amplitude $0.93\pm0.06$ times that measured toward quasars. The agreement holds for pairs free of foreground-light contamination
(angular separations $\theta>10''$) and at matched foreground redshift. Mg\,\textsc{ii} is
also detected around ELGs toward background ELGs. To our knowledge, this is the largest galaxy--galaxy sample used to detect metal
absorption. With quasar backgrounds as the reference, we trace Mg\,\textsc{ii} from 15\,kpc to 2\,Mpc, Fe\,\textsc{ii} to $\approx2$\,Mpc, and C\,\textsc{iv} around ELGs from 50\,kpc to 2\,Mpc. Around both LRGs and
ELGs, the profiles flatten at one to two virial radii, and the velocity dispersion of the gas rises from sub-virial (LRGs) and near-virial (ELGs) values in the inner halo to $\approx 250$--$300$\,km\,s$^{-1}$ on Mpc scales, consistent with a growing contribution from gas in neighboring halos. Compared
with DESI\,$\times$\,ACT  kinematic Sunyaev–Zel'dovich (kSZ) measurements, and assuming a generalized NFW electron profile fitted to them, we find that the \MgII-to-electron column ratio around LRGs falls by a factor of $\approx3$ from the inner halo to 300\,kpc and is consistent with a constant value beyond. This shows that the cool, metal-enriched gas is more centrally concentrated than the ionized gas traced by the kSZ effect within the halo.
All detections pass control and null tests. Galaxy--galaxy stacking opens the most numerous
pairs in DESI and future surveys to circumgalactic studies.
\end{abstract}




\section{Introduction}\label{sec:intro}

The circumgalactic medium (CGM) is the gaseous halo that surrounds galaxies out to roughly their virial
radius. It is where galactic outflows deposit metals, where accreted gas cools onto the disk, and where
a large fraction of the baryons and metals associated with a halo may reside
\citep{Tumlinson2017,PerouxHowk2020}. The CGM is too diffuse to be seen in emission except in its densest regions \citep{Augustin2018, Dutta2023},
so most of what is known about it comes from absorption lines in the spectra of background
sources. Since strong \MgII\ absorbers were found to be associated with galaxies at small projected
separations \citep{Bergeron1986,Steidel1994}, galaxy--absorber pairs have been used to map the incidence,
equivalent width (EW) and kinematics of the cool ($T\sim10^4$\,K) metal-enriched gas as a function of impact
parameter, galaxy mass, orientation, star-formation rate and redshift
\citep{Bouche2006,Gauthier2009,Lundgren2009,Chen2010,Nielsen2013,Werk2014}.

Large spectroscopic surveys made a statistical version of this measurement possible. The spectra of many background quasars are stacked in the rest frame of foreground galaxies, and the mean absorption is measured down to the m\AA\ level as a function of projected distance. With the Sloan Digital Sky Survey (SDSS), stacks of this kind traced \MgII, \FeII\ and \CaII\ around luminous red galaxies (LRGs)
and emission-line galaxies (ELGs) from tens of kpc to tens of Mpc \citep{ZhuMenard2013,Zhu2014,PerezRafols2015,Huang2016,LanMo2018,Lan2020,Anand2021,Anand2022}. They showed that cool metal-enriched gas is ubiquitous even around massive quiescent galaxies, with non-zero covering fractions out to Mpc scales. The covering fraction of \MgII\ around these passive galaxies is, however, lower by a factor of 2--5 than around star-forming galaxies \citep{LanMo2018,Anand2021} within $100\, \rm kpc$. On the other hand, the relative kinematics of the absorbing gas are sub-virial around passive galaxies, compared to approximately virial kinematics around emission-line galaxies \citep{Nielsen2015,Huang2016,LanMo2018,Anand2021}. The \MgII~surface mass density profiles change from one-halo to two-halo behavior near $\sim1$\,Mpc \citep{Zhu2014,Zu2021,Wu2025}, and \MgII\ absorbers around massive galaxies and clusters extend to tens of Mpc \citep{Anand2021,Anand2022} and to large velocity offsets, which has been interpreted as a signature of feedback \citep{Kauffmann2017}.

The Dark Energy Spectroscopic Instrument \citep[DESI;][]{DESI2016a,DESI2022} is now extending these measurements to much larger
samples \citep{DESIEDR,DESIDR1}. With quasars from its early data and first data releases, DESI studies have measured how the mean \MgII\
absorption depends on stellar mass, star-formation rate and azimuthal angle \citep{Chen2025DESI,WuLi2026}. They have also measured its
evolution with redshift around LRGs and ELGs \citep{Chang2025,Wu2025,Lan2025}, the \CaII\ absorption around low-redshift galaxies
\citep{Ng2025}, the multiphase (\MgII\ and \CIV) CGM of star-forming galaxies at $z\sim1$--2 \citep{Zou2024,Lan2025}, and the relative
extents of the \CaII, \MgII\ and \CIV\ phases \citep{Kong2026}. Around radio galaxies and brightest cluster galaxies, they have traced the cool gas out
to $\sim10$\,Mpc \citep{Chang2024,ZhuR2026}. Catalogs of individual \MgII, \CIV\ and \NaI\ absorbers complement the stacks \citep{ZhuMenard2013b,Anand2021,Napolitano2023,Anand2025CIV,AnandMuzahid2026}. All of these measurements use quasars as background sources.

Quasar sightlines have one important practical limitation: quasars are relatively rare on the sky. The DESI quasar density is $\sim200$\,deg$^{-2}$, compared with $\sim600$\,deg$^{-2}$ for LRGs and $\sim10^3$\,deg$^{-2}$ for ELGs and bright galaxies (BGS). This limits the number of foreground--background pairs, particularly at small impact parameters where the absorption signal is strongest. Background galaxies provide a much denser set of sightlines and therefore greatly increase the available pair statistics. Unlike point-like quasars, their extended emission also averages the absorption over a finite transverse area of the foreground CGM, of order $\sim10$\,kpc. The price is a lower signal-to-noise ratio per spectrum. In addition, galaxy spectra contain their own stellar and nebular features, which must be modeled. At small separations, foreground-galaxy light can contaminate the background spectrum and introduce coherent features when stacked in the foreground rest frame. 

The use of galaxies as background sources is not new. They have been used in Lyman-break galaxy surveys at $z\sim2$--3 \citep{Steidel2010,ChenY2020,Prusinski2025} and in VUDS \citep{MendezHernandez2022}. At $z\lesssim1$, they have been used for single bright pairs \citep{Rubin2010,DiamondStanic2016}, stacks of zCOSMOS and PRIMUS spectra \citep{Bordoloi2011,Bordoloi2014,Rubin2018,Rubin2018b}, MUSE fields \citep{Santo2026,MEGAFLOW14}, and gravitational arcs \citep{Lopez2018,Barone2024}. Background galaxies also underlie Ly$\alpha$-forest tomography \citep{Lee2014CLAMATO,Newman2020LATIS} and measurements of H\,\textsc{i} absorption around Ly$\alpha$ emitters in HETDEX \citep{MirzaKhanlari2025}. The metal-line studies, however, used samples of only one to a few thousand pairs. Within DESI, Lyman-break galaxies have so far been used as background sources for the Ly$\alpha$ forest at $z\sim2.7$ \citep{HerreraAlcantar2025}, and galaxy spectra have been stacked in searches for dark-matter lines \citep{Ganguly2026}.

Here we show that DESI makes galaxy--galaxy CGM absorption measurements routine. We stack the continuum-normalised spectra of \NbgAll\ LRGs, ELGs, BGS galaxies, and quasars in the rest frames of \NfgUsed\ foreground LRGs, ELGs, and BGS galaxies. We use all foreground--background combinations. With \NlrgGal\ LRG--galaxy pairs, we detect \MgII\ around LRGs using ELG and LRG background spectra at a combined significance of \SigLRGgal. To our knowledge, this is the first measurement of transverse CGM metal absorption using DESI galaxy spectra as background sources, and the largest galaxy-background sample used for metal-line absorption to date. The resulting \MgII\ profiles agree with those measured toward quasars. At the smallest impact parameters, where quasar pairs are scarcest, the ELG-background stack around LRGs already reaches a higher signal-to-noise ratio than the quasar-background stack. \Boryana{In a complementary study, \citet{HotinliInPrep} measures the mean \MgII\ absorption around LRGs and ELGs using DESI DR1 quasar spectra. When we use the same radial bins and integration window for the \MgII\ doublet, the two analyses agree to within a few per cent for all six measurements between 30 and 200~kpc. For BGS galaxies of similar stellar mass and redshift, \citet{HotinliInPrep} also finds about twice as much \MgII\ absorption at 25--100~kpc around galaxies with stronger H$\alpha$ emission.}

The quasar-background stacks provide the reference profiles. We use them to trace \MgII,\, \FeII,\, \MgI\ and \CIV\ within 500\,kpc, and \MgII,\, \FeII,\ and \CIV\ out to 2\,Mpc, to measure rest-frame equivalent widths, linear-regime surface densities, saturation and relative gas kinematics, and to separate
absorption in the foreground halos from that in correlated neighboring halos. \ifksz We also compare the ion columns with the kinematic Sunyaev--Zel'dovich (kSZ) electron columns measured by cross-correlating DESI with the Atacama Cosmology Telescope \Boryana{\citep[ACT;][]{RiedGuachalla2025,Hadzhiyska2025baryons,KSZLRG2026,KSZBGS2026}}. To our knowledge, this is the first direct comparison of stacked CGM metal-ion columns with kSZ electron columns. \fi The radial extent and velocity structure of the metal-enriched gas provide constraints on feedback. We validate the detections with control stacks and null tests, and
calibrate the pipeline through injection--recovery tests.

The paper is organized as follows. Section~\ref{sec:data} describes the DESI DR1 data and pair samples. Section~\ref{sec:methods} details the flux normalization, stacking, EW measurements, uncertainties, and conversion to column density. Section~\ref{sec:results} presents the galaxy--galaxy detections first, then the quasar-background reference profiles, the Mpc-scale absorption and the kSZ comparison, while Section~\ref{sec:tests} describes the validation tests; the redshift evolution and the supplementary figures and tables are in the appendices. We compare with previous work and discuss the results in Sec.~\ref{sec:discussion}, and summarize our conclusions in Sec.~\ref{sec:conclusions}. We adopt the Planck 2018 cosmology \citep{Planck2018}. All distances are physical (proper), and all EWs are measured in the foreground rest frame. Throughout, ``X\ra Y'' denotes foreground tracer X paired with background tracer Y.

\section{Data}\label{sec:data}
\begin{figure*}
\includegraphics[width=\textwidth]{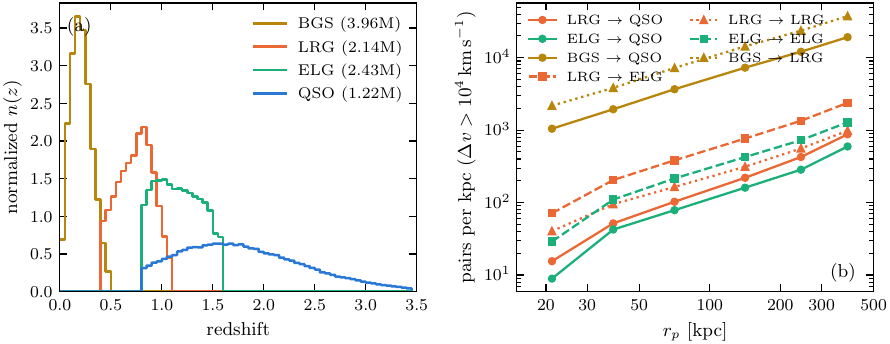}
\caption{\label{fig:sample}(a) Normalized redshift distributions of the four DESI DR1 tracers used as foregrounds and backgrounds (sample sizes in the legend).
(b) Number of foreground--background pairs per kpc of physical impact parameter ($\Delta v>10^4$\,\kms, $\theta>3''$)
for representative combinations. Line style encodes the background tracer, color the foreground tracer. ELG
backgrounds outnumber quasar backgrounds by factors of 3--5 for LRG foregrounds (LRG backgrounds by 1.3--2.7), and galaxy
backgrounds together outnumber quasars by a factor of $\approx7$ for BGS foregrounds.}
\end{figure*}

\subsection{DESI DR1}
DESI is a robotic, fiber-fed spectrograph on the Mayall 4-m telescope at Kitt Peak National Observatory. It has 5000 fibers of $1.5''$ diameter feeding ten three-arm spectrographs, which cover $3600$--$9824$\,\AA\ at a resolution $R\simeq2000$--$5500$ \citep{DESI2016b,DESI2022,Silber2023,Miller2024,Poppett2024}.
DR1 contains observations from the first 13 months of the main survey \citep{Schlafly2023,DESIDR1}, processed with the \texttt{iron}
version of the spectroscopic pipeline \citep{Guy2023}. We use the per-HEALPix coadded spectra (\texttt{coadd-main-dark-*.fits} and \texttt{coadd-main-bright-*.fits}).
These provide the flux, inverse variance, mask and resolution matrix for each of the three cameras. We also use the
redrock redshift catalogs (\texttt{redrock-*.fits}), which give each target's best-fitting spectral type
and principal-component coefficients \citep{Anand2024redrock,Bailey_redrock2026}. All data were accessed from the public DR1
mirror, and only the required rows of each coadd file were retrieved (Sec.~\ref{sec:fetch}).

\subsection{Foreground and background samples}
We draw all tracers, selected as described in Refs.~\citep{Myers2023,DESISV2024}, from the DR1 large-scale-structure (LSS) clustering catalogs v1.5 \citep{DESI2024II,Ross2025}.
These contain only objects with secure redshifts and apply the survey veto masks. We use:
\begin{itemize}
\item \textbf{LRG}: $2.14\times10^6$ luminous red galaxies with $0.4<z<1.1$ \citep{Zhou2023}.
\item \textbf{ELG}: $2.43\times10^6$ emission-line galaxies (the \texttt{ELG\_LOPnotqso} sample) with $0.8<z<1.6$ \citep{Raichoor2023}.
\item \textbf{BGS}: $3.96\times10^6$ bright-galaxy-survey galaxies (\texttt{BGS\_BRIGHT}) with $0.01<z<0.5$ \citep{Hahn2023}.
\item \textbf{QSO}: $1.22\times10^6$ quasars with $0.8<z<3.5$ \citep{Chaussidon2023}.
\end{itemize}
The redshift distributions are shown in Fig.~\ref{fig:sample}(a). LRGs are predominantly central galaxies of
group-scale halos ($M_{200c}\sim10^{13}$--$10^{13.5}M_\odot$), ELGs occupy $\sim10^{12}M_\odot$ halos, and BGS galaxies span a broad range of stellar and halo masses. In the figures and in the interpretation we adopt fiducial masses $M_{200c}=10^{13.3}$ and $10^{12.0}M_\odot$ at $z=0.7$ and $1.1$ for LRGs and ELGs \citep{Yu_SHAM2024}. \Boryana{For the BGS galaxies we use a halo mass only in the kSZ comparison (Sec.~\ref{sec:res_ksz}), where we adopt the mean mass of the kSZ sample.} The corresponding virial radii are
$R_{200c}=439$ and $138$\,kpc, and the one-dimensional virial velocity dispersions,
\begin{equation}
\sigma_{\rm 1D}=\frac{V_{200c}}{\sqrt2},
\end{equation}
are 313 and 125\,\kms. These values set the secondary axes of our figures, the fit range of the column-density profiles (Sec.~\ref{sec:columns}), and the halo biases of the two-halo analysis
(Sec.~\ref{sec:res_mpc}). None of the EW measurements depends on them.

\subsection{Pairs}\label{sec:pairs}
For every foreground--background combination we find all pairs within a projected physical separation
\begin{equation}
\rp=D_A(z_{\rm fg})\,\theta<500\,{\rm kpc},
\end{equation}
where $D_A(z_{\rm fg})$ is the physical angular-diameter distance to the foreground and $\theta$ the angular separation, with the background behind the foreground by a velocity separation
\begin{equation}
\Delta v=\frac{c\,(z_{\rm bg}-z_{\rm fg})}{1+z_{\rm fg}}>10^4\,{\rm km\,s^{-1}}.
\end{equation} The large velocity separation ensures that the background is
unrelated to the foreground environment and that its own emission and absorption features do not overlap the foreground
lines. The search uses a kd-tree on three-dimensional unit vectors with a per-foreground angular radius, so pairs across
RA$=0$ and at high declination are handled correctly. We further require $\theta>3''$ (twice the fiber diameter) and
$\rp>15$\,kpc. The close-pair galaxy sample is not completeness-corrected for DESI fiber-assignment effects; since our observable is the mean absorption of the observed foreground--background pairs rather than their abundance, we do not apply pair-completeness weights. We consider eleven combinations: every foreground tracer with every background tracer at higher redshift.
The pair counts per $\rp$ bin are given in Table~\ref{tab:pairs} and Fig.~\ref{fig:sample}(b). The numbers illustrate the
point of this paper. Within 100\,kpc, there are about four times as many LRG\ra ELG pairs as LRG\ra QSO pairs. Similarly, around low-redshift BGS foregrounds, galaxy backgrounds provide about seven times as many pairs as quasars within 50\,kpc.

To keep the data volume manageable we retrieved background spectra only out to a combination-dependent maximum
separation $\rp^{\max}$ between 50 and 500\,kpc (Table~\ref{tab:pairs}). After the quality cuts of Sec.~\ref{sec:prep} this gives $\approx10^6$ background
spectra paired with $\approx10^6$ foreground galaxies. For the Mpc-scale analysis (Sec.~\ref{sec:res_mpc}) we also retrieved the quasar backgrounds
of LRGs and ELGs out to 2\,Mpc, which brings the total to $1.8\times10^6$ spectra.

\input{pairs.tex}

\section{Methods}\label{sec:methods}

\subsection{Retrieving spectra and evaluating the fitted models}\label{sec:fetch}

For each background source, we retrieve the DESI flux and inverse variance from the three cameras and use the corresponding \texttt{redrock} best-fit redshift model as the continuum. The model is evaluated on the observed wavelength grid and convolved with a per-camera mean resolution matrix. Its row sums can deviate from unity by up to $\sim8\%$ at a few wavelengths because of masked pixels; we correct for this effect. The approximation primarily affects narrow spectral features intrinsic to the background source, which are smeared out when stacking in the foreground rest frame. Injection tests described in Sec.~\ref{sec:inj} show that the resulting bias is at most a few per cent.

For each camera, we divide the flux $f$ by the continuum model $m$ and propagate the inverse variance,
\begin{equation}
F=\frac{f}{m},\qquad {\rm ivar}_F=m^2\,{\rm ivar}_f .
\end{equation} The three cameras are then combined on the common wavelength grid using inverse-variance weighting in their overlap regions. The spectra are processed in independent HEALPix chunks and the resulting partial stacks are combined.

\subsection{Pre-processing of each background spectrum}\label{sec:prep}
Each normalised spectrum is processed as follows.
\begin{enumerate}
\item \emph{Redshift consistency.} We discard a background if its redrock redshift differs from its LSS-catalog
redshift by more than $0.005(1+z)$, because the model is then evaluated at the wrong redshift ($1.0\%$ of backgrounds,
mostly quasars whose catalog redshifts come from the quasar afterburners). Galaxy-tracer backgrounds classified by redrock
as QSO are also dropped from the galaxy-background stacks ($\sim$1.5\%).
\item \emph{Masks.} We mask $\pm5$\,\AA\ around the strongest sky lines, the telluric A and B bands, and $\pm600$\,\kms\
($\pm1800$\,\kms\ for quasars) around the emission lines of the background itself. For quasars we also mask the Ly$\alpha$ forest.
\item \emph{Outliers.} We reject pixels with
\begin{equation}
(F-1)\sqrt{{\rm ivar}_F}>5 \quad\text{or}\quad F\sqrt{{\rm ivar}_F}<-5,
\end{equation}
i.e.\ cosmic rays and sky residuals, and significantly negative flux. We deliberately do \emph{not} clip absorption: a symmetric clip
would remove strong absorbers from bright quasar spectra.
\item \emph{Continuum refinement.} We divide $F$ by an inverse-variance-weighted Gaussian smoothing of itself with
$\sigma=100$\,\AA\ (observed frame). This removes broad model mismatches, such as quasar emission-line residuals and
flux-calibration wiggles. The same smoothing is applied to every pixel. Excluding the expected line windows from the
continuum estimate would make the continuum statistically independent of the pixel noise inside the windows but not
outside them. For low-S/N spectra this produces a spurious excess of flux inside the windows.
With $\sigma=100$\,\AA\ the continuum absorbs only a few per cent of a narrow line's EW, and this is included in the
transfer function of Sec.~\ref{sec:inj}.
\item \emph{Weights.} The pixel weight is a running median of the inverse variance of the normalised flux over 41 pixels, capped at a
per-pixel S/N of 10,
\begin{equation}
w=\min\bigl[\,{\rm med}_{41}\bigl({\rm ivar}_F\bigr),\,100\bigr].
\end{equation} The running median is needed because the DESI inverse variance includes the source's
Poisson noise: absorbed pixels of bright backgrounds would otherwise receive higher weight than their neighbors,
biasing the weighted mean EW high. The cap keeps a few bright quasars from dominating the stacks.
\end{enumerate}

\subsection{Stacking in the foreground rest frame}
Each background enters the stack once per foreground paired with it. The pre-processed spectrum is shifted to the
foreground rest frame and assigned to a logarithmic rest-frame grid with 45\,\kms\ pixels. For every combination and $\rp$ bin (Table~\ref{tab:pairs}; quasar backgrounds also have four bins between 500\,kpc and 2\,Mpc) we accumulate the weighted sums of the flux and of the weights separately in 48 jackknife regions. The regions are built
by ordering the pairs by the nested HEALPix ($N_{\rm side}=64$) index of the background and splitting them into 48
groups with equal numbers of pairs, which gives spatially compact regions. The stacked spectrum is the weighted mean of the normalised fluxes,
\begin{equation}
\bar F(\lambda)=\frac{\sum_i w_i F_i(\lambda)}{\sum_i w_i}.
\end{equation}
Figures~\ref{fig:stack_gal} and~\ref{fig:stack_qso} show examples.

\paragraph*{Control stacks.} Alongside every stack we build a control stack. Each pair is stacked at the redshift of a
different foreground. Pairs of the same combination and $\rp$ bin are sorted by background redshift, and the control
redshift is chosen at random among the 25 nearest neighbors in this ordering, subject to the same $\Delta v>10^4$\,\kms\
cut. Pairs without a valid control after 30 draws ($<1$\%) are omitted from the control only.
The control redshift is never taken from a pair with the same background, and never within $1000$\,\kms\ of any real
foreground of that background. The control therefore has the same distributions of stacking redshift and background
redshift as the data, but no physical connection between absorber and foreground. It is the null hypothesis for every
measurement.

\subsection{Equivalent widths}\label{sec:ew}
For isolated lines we measure the rest-frame EW in a window extending $500$\,\kms\ beyond the line center(s), relative to a local
linear continuum fitted to sidebands on either side that exclude all other lines in our list,
\begin{equation}
W_0=\sum_{\rm window}\Bigl(1-\frac{\bar F}{C}\Bigr)\,\Delta\lambda,
\end{equation}
where $C$ is that continuum. If less than 80\% of the window is covered,
the bin is discarded; all detections reported here are fully covered. The two lines of the \MgII\ doublet are only 770\,\kms\ apart, so
single-line windows would overlap and overestimate each line. For \MgII\ we therefore fit two Gaussians with a common velocity offset
and width and free amplitudes, times a linear continuum, and quote the Gaussian areas as the EWs. We also measure the total \MgII\ doublet
EW in a single window spanning both lines. It does not depend on the fit and is our significance measure for the low-S/N
galaxy-background stacks. For the \CIV\ doublet we quote only the total EW of both lines. Our line list includes \CIV, \textsc{Si\,ii},
six \FeII\ transitions, \AlII, \AlIII, Mn~\textsc{ii}, \MgII, \MgI, Ti~\textsc{ii}, \CaII\ H and K, Ca~\textsc{i} and Na~\textsc{i}. We also measure
diagnostics of foreground light that cannot arise from diffuse gas, namely [\textsc{Oii}], H$\delta$, the G band, H$\beta$,
[\textsc{Oiii}], \MgI\,b and H$\alpha$. Throughout, ``\MgII\,$\lambda2796$'' and ``$\lambda2803$'' denote the Gaussian areas of the joint
doublet fit, whereas ``\MgII\ total'', ``\CIV'' and ``\NaI\ D'' denote the integrated EW of both lines in one window. The 500\,\kms\
half-width contains nearly all of the flux of lines as broad as the stacked ones, and the EWs of the robust detections change by less than
$1\sigma$ when it is varied between 400 and 800\,\kms.

\subsection{Uncertainties and detection criteria}\label{sec:errors}

Our primary uncertainty is the delete-one jackknife over the 48 sky regions, $\sigma_{\rm jk}$. Absorbers are rare and
strong, so the scatter between sightlines dominates the error budget. $\sigma_{\rm jk}$ is typically 1.5--3 times the
white-noise expectation for detected lines. With only $K\lesssim48$ regions the jackknife ratio approximately follows a Student-$t$
distribution. We convert it to a Gaussian-equivalent significance with $K_{\rm eff}-1$ degrees of freedom, where
\begin{equation}
K_{\rm eff}=\frac{\bigl(\sum_k d_k\bigr)^2}{\sum_k d_k^2}
\end{equation}
is the effective number of regions and $d_k$ is the weight of region $k$ in the line window. We require $K_{\rm eff}\geq15$. For the strongest detections this conversion gives significances well below the ratio ${\rm EW}/\sigma_{\rm jk}$ (e.g.\ $10.6\sigma$ for ${\rm EW}/\sigma_{\rm jk}=22$ in the LRG$\to$QSO 100--200\,kpc bin).

As an independent check we measure EWs in every stack at 300 random line-free (``null'') rest wavelengths. From their robust scatter,
normalised by the white-noise prediction, we derive a second uncertainty $\sigma_{\rm null}$ for each line from the null windows at similar
wavelengths. We run 555 (combination, $\rp$ bin, line) tests of metal absorption within 500\,kpc. The one-sided Bonferroni threshold for a family-wise false-positive probability of 5\% is $3.75\sigma$. We therefore call a detection \emph{robust} if its jackknife S/N is $\geq3.75$ and its $\sigma_{\rm null}$-based S/N is $\geq3$, and \emph{suggestive} if $3\le{\rm S/N}<3.75$. With up to $\sim10^6$ pairs per bin, the statistical errors approach the level of residual systematics that are tied to fixed observed or background rest-frame wavelengths (Sec.~\ref{sec:tests}). Such systematics appear equally in the control stack. Where the control itself shows a $\geq3\sigma$ feature at a line, we therefore also require the data--control difference to exceed $3\sigma$.

For the Mpc-scale profiles of Sec.~\ref{sec:res_mpc}, where the statistical errors reach $\approx2$\,m\AA, we use control-subtracted
EWs, $W-W_{\rm ctrl}$. Their uncertainties, $(\sigma^2+\sigma_{\rm ctrl}^2)^{1/2}$, are multiplied by the width of the null-window S/N distribution of the same stack and bin whenever that width exceeds unity (by up to a factor of 1.6 at 1--2\,Mpc).

\subsection{Injection--recovery}\label{sec:inj}

To calibrate the full analysis downstream of the redrock model (continuum normalization and refinement, clipping, weighting, rest-frame binning and EW estimators), we multiply every background spectrum, \emph{before} any processing, by Gaussian absorption lines of known EW, with widths close to those of
the stacked lines, placed at its control redshift. We then run the identical pipeline. The injected lines are \MgII, \FeII\ $\lambda2600$
and $\lambda2383$, \CaII\ K and \CIV, with EWs of 0.1--0.3\,\AA. The control stack then contains only the injected lines, so the ratio of
measured to injected EW is the transfer function. Toward quasars it is 0.97--0.99 for the \MgII\ doublet fit and the \CIV\ window, and
0.92--0.97 for the single-line windows of \FeII\ and \CaII. The small deficit comes from the truncation of the line wings by the window and
from the continuum smoothing, which removes more of the lines observed in the red. For galaxy backgrounds the recovery is consistent with
unity within its larger errors, except for ELG\ra ELG \MgII\,$\lambda2796$ ($1.19\pm0.08$). We do not correct the measurements for these factors, which are smaller than the statistical uncertainties of all but the highest-S/N quasar-background bins. This test was run on the initial data subset described in Sec.~\ref{sec:tests}.

\subsection{Foreground light}\label{sec:fglight}
At small angular separations a fraction of the foreground galaxy's light enters the background fiber. This imprints the
foreground's stellar absorption features (\CaII\ H\&K, the G band, \MgI\,b, \NaI\ D, Balmer lines) and nebular emission
lines at exactly $z_{\rm fg}$. Diffuse CGM gas does not produce the G band, Balmer absorption or \MgI\,b at measurable
levels, so these features diagnose contamination. We report them alongside the CGM lines, and we test contamination
directly by restricting to $\theta>10''$ (Sec.~\ref{sec:res_fglight}). \CaII\ and \NaI\,D also arise in cool gas, so for these lines contamination is identified by the accompanying stellar-only features.

\subsection{Column densities and surface mass densities}\label{sec:columns}

In the optically thin (linear) limit the mean column density of an ion follows from the mean EW of a line,
\begin{equation}
\langle N\rangle = 1.13\times10^{20}\,{\rm cm^{-2}}\;\frac{\Wo/\text{\AA}}{f\,(\lambda/\text{\AA})^2},
\end{equation}
with oscillator strength $f$ \citep{Morton2003}. When individual absorbers are saturated this is a lower limit. Because it
is linear in $W$, it is also the correct mean over a population of unsaturated absorbers, including sightlines with no
absorption. We quote linear columns from \MgII\,$\lambda2803$ (the weaker member of the doublet), from \CIV\,$\lambda1548$ (taking
2/3 of the total doublet EW, the optically thin fraction), and from \FeII\,$\lambda2600$. The corresponding ion surface mass density is
\begin{equation}
\Sigma_{\rm ion}=m_{\rm ion}\,\langle N\rangle .
\end{equation} where $m_{\rm ion}$ is the ion mass. Because the column is proportional to the EW in this limit, the
radial slopes fitted below apply equally to the EW profiles.

We fit each linear-column profile with a power law,
\begin{equation}
\langle N\rangle(\rp)=N_{100}\left(\frac{\rp}{100\,{\rm kpc}}\right)^{-\alpha}.
\end{equation} The fit uses bins detected at $>2\sigma$ with $\rp>25$\,kpc and with
centers inside $2R_{200c}$. Beyond that radius the profiles flatten into the two-halo regime (Sec.~\ref{sec:res_mpc}). The outermost
fitted bins already contain a substantial two-halo contribution, which slightly flattens the fitted slopes. The fits are listed in Table~\ref{tab:fits} (Appendix~\ref{app:figs}).

For a spherically symmetric distribution, the projected power law corresponds to a three-dimensional ion density
\begin{equation}
n_{\rm ion}(r)=n_{100}\left(\frac{r}{100\,{\rm kpc}}\right)^{-(\alpha+1)},
\end{equation}
where the Abel deprojection (valid for $\alpha>0$) gives
\begin{equation}
n_{100}=\frac{\Gamma[(\alpha+1)/2]}{\sqrt{\pi}\,\Gamma(\alpha/2)}\,\frac{N_{100}}{100\,{\rm kpc}} .
\end{equation}
The ion density is the product of the metallicity, the ionization fraction of the ion and the hydrogen density,
\begin{equation}
\frac{n_{\rm ion}(r)}{(X/{\rm H})_\odot}=\frac{Z}{Z_\odot}\,f_{\rm ion}\,n_{\rm H}(r),
\label{eq:zfn}
\end{equation}
where $(X/{\rm H})_\odot$ is the solar abundance of the element \citep{Asplund2009}. Equation~(\ref{eq:zfn}) gives the
metallicity $\times$ density profile of the gas traced by each ion, with three caveats. First, the stacks constrain only the
product of the three factors, which cannot be separated without a model. Second, the product is a lower limit, because it
inherits the linear-column assumption and because depletion onto dust lowers the gas-phase abundances of Mg and Fe. The
density $n_{\rm H}$ is also a volume average that includes the filling factor of the cool phase, not the density of
individual clouds. Third, the deprojection assumes spherical symmetry and a single power law along the entire sightline,
which fails beyond $\approx2R_{200c}$, where the profiles flatten into the two-halo regime.

\subsection{Kinematics}\label{sec:kin_methods}

The velocity width $\sigma_{\rm obs}$ of the joint \MgII\ doublet fit contains contributions from the gas velocity distribution along the
sightlines, the spectral resolution ($\sigma_{\rm inst}\approx45$\,\kms\ in the blue camera, which we adopt for all combinations; for ELGs at $z>1.12$, where Mg\,\textsc{ii} falls in the higher-resolution red camera, this underestimates $\sigma_v$ by a few per cent at the smallest dispersions). The velocity width $\sigma_{\rm obs}$ of the joint \MgII\ doublet fit contains contributions from the gas velocity distribution along the sightlines, the spectral resolution ($\sigma_{\rm inst}\approx45$\,km\,s$^{-1}$ in the blue camera, which we adopt for all combinations; for ELGs at $z>1.12$, where \MgII\ falls in the higher-resolution red camera, this underestimates $\sigma_v$ by a few per cent at the smallest dispersions), the foreground redshift uncertainties ($\sigma_z\approx35$, 10 and 15\,km\,s$^{-1}$ for LRGs, ELGs and BGS galaxies; \citealt{DESI2022,Guy2023}), and the rest-frame pixelization ($\sigma_{\rm pix}=13$\,km\,s$^{-1}$). We subtract the latter three in quadrature to obtain the intrinsic dispersion, 

\begin{equation}
\sigma_v^2=\sigma_{\rm obs}^2-\sigma_{\rm inst}^2-\sigma_z^2-\sigma_{\rm pix}^2 .
\end{equation}

In a stack over many sightlines, radial outflows and inflows both produce absorption symmetric about $z_{\rm fg}$. Gas on
the near side of the galaxy and gas on the far side contribute velocities of opposite sign. The stacked absorption
therefore constrains the velocity \emph{dispersion} and its radial dependence, but not the sign of radial flows, unless
orientation information is added. A net offset of the fitted velocity centroid, $v_0\neq0$, would instead indicate a redshift bias or an
asymmetric velocity distribution.

\section{Results}\label{sec:results}

\subsection{Overview}
We present the galaxy--galaxy measurements first (Sec.~\ref{sec:res_gal}); the quasar-background stacks that serve as reference follow (Secs.~\ref{sec:res_qso}--\ref{sec:res_mpc}).

Figure~\ref{fig:snr} (Appendix~\ref{app:figs}) summarizes the maximum significance of every line for every combination, and Table~\ref{tab:ew} (Appendix~\ref{app:figs})
lists the EWs of the principal lines. Robust detections cover:
\begin{itemize}
\item \MgII\ (15--500\,kpc), \FeII\ $\lambda\lambda2344,2383,2587,2600$ and \MgI\ around LRGs with quasar backgrounds;
\item \MgII\ (15--500\,kpc), \FeII, \MgI\ and \CIV\ (50--500\,kpc) around ELGs with quasar backgrounds;
\item \MgII\ (15--200\,kpc) and \FeII\,$\lambda2383$ (50--100\,kpc) around LRGs with ELG backgrounds, and Mg\,\textsc{ii} around LRGs with LRG backgrounds (50--100\,kpc);
\item \MgII\ and \FeII\ around ELGs with ELG backgrounds;
\item \MgII\ (15--100\,kpc), \CaII\,K and Na\,\textsc{i}\,D (15--30\,kpc) around BGS galaxies with quasar backgrounds, and \MgII\ around BGS galaxies with ELG backgrounds (30--50\,kpc).
\end{itemize}
\AlII\ and \AlIII\ around ELGs reach $3.0$--$3.2\sigma$ in a single bin and do not survive the trials correction. We
consider them suggestive only. On Mpc scales (Sec.~\ref{sec:res_mpc}), \MgII\ is detected out to 2\,Mpc around LRGs and ELGs, \FeII\ out to 2\,Mpc around LRGs, and \CIV\ out to 2\,Mpc around ELGs.

\subsection{Galaxy--galaxy pairs}\label{sec:res_gal}
\begin{figure*}
\includegraphics[width=\textwidth]{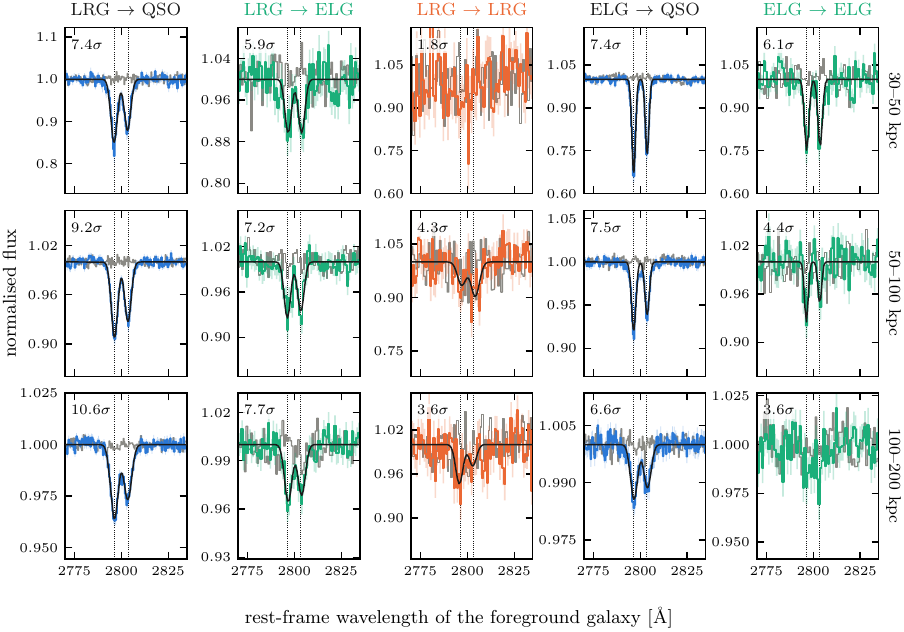}
\caption{\label{fig:stack_gal}The \MgII\ doublet around LRGs (left three columns) and ELGs (right two columns), stacked with
background quasars, ELGs and LRGs in three $\rp$ bins. Colored curves: stacks with jackknife $1\sigma$ bands (galaxy
backgrounds rebinned by two pixels); gray: shuffled-redshift controls; black: joint doublet fits (shown where the
$\lambda2796$ fit exceeds $2.5\sigma$). Numbers give the Gaussian-equivalent jackknife significance (Sec.~\ref{sec:errors}) of the total doublet EW, which is lower than ${\rm EW}/\sigma_{\rm jk}$ for the strongest detections.}
\end{figure*}
\begin{figure*}
\includegraphics[width=\textwidth]{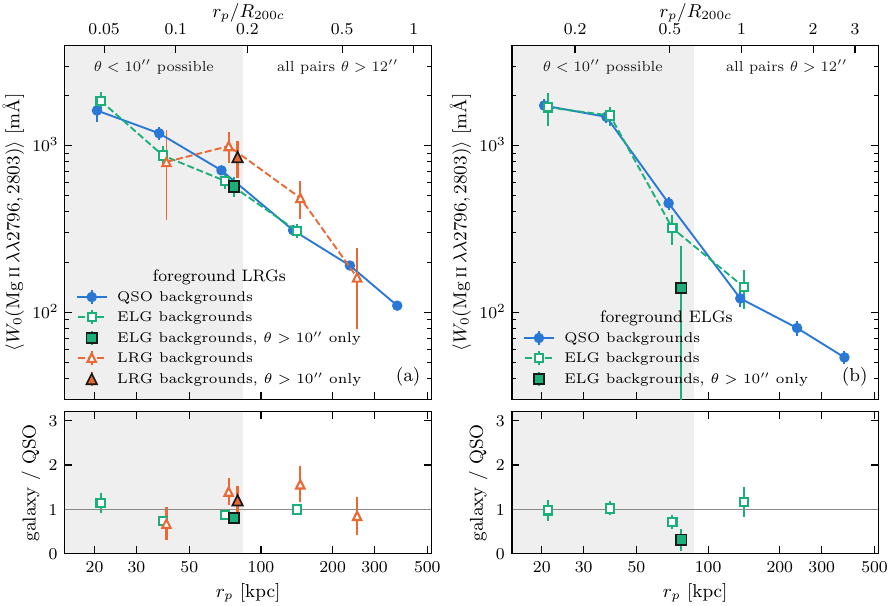}
\caption{\label{fig:consistency}Consistency of the CGM absorption measured with different background sources.
Top: total \MgII\ $\lambda\lambda2796,2803$ EW around LRGs (a) and ELGs (b) toward quasars (filled circles), ELGs (open
squares) and LRGs (open triangles). Bottom: ratio of the galaxy-background to quasar-background EW in the same bin. Black-edged symbols: pairs with $\theta>10''$ only. The shaded range marks impact parameters at which pairs with $\theta<10''$ exist ($\rp<83$\,kpc for LRGs, $<86$\,kpc for ELGs); at $\rp\geq100$\,kpc all pairs have $\theta>12''$.}
\end{figure*}

Figure~\ref{fig:stack_gal} is the central result of this work. It compares the \MgII\ region of stacks around LRGs
built with quasar, ELG and LRG backgrounds, and around ELGs built with quasar and ELG backgrounds, in three $\rp$ bins.
The doublet is detected with every background type. Around LRGs it is detected at 5.9--7.7$\sigma$ per bin toward ELGs out to 200\,kpc and at
$4.3\sigma$ toward LRGs at 50--100\,kpc. Around ELGs it is detected at 4--6$\sigma$ per bin toward ELGs within 100\,kpc, and around BGS
galaxies at $z>0.29$, whose \MgII\ falls in the DESI band, at $4.4\sigma$ toward ELGs at 30--50\,kpc. The doublet fits to the
galaxy-background stacks give velocity centroids and widths consistent with those toward quasars. To combine the bins, we fit the
LRG\ra QSO total-doublet profile to all LRG\ra ELG and LRG\ra LRG measurements with a single free amplitude $A$. \Boryana{This matched filter gives $A=\AmpLRGgalval$ ($A/\sigma_A=16$, treating the $\rp$ bins as independent), an amplitude consistent with that toward quasars. Summing the per-bin significances in quadrature gives a \SigLRGgal\ detection of Mg\,\textsc{ii} around LRGs with galaxy background sources.} The LRG\ra ELG signal at 100--200\,kpc ($7.7\sigma$) comes entirely from pairs at $\theta>12''$, where foreground
light is negligible (Sec.~\ref{sec:res_fglight}), and is the cleanest single measurement of this paper.

Figure~\ref{fig:consistency} compares the total \MgII\ EW profiles directly. Around LRGs, the ELG-background profile agrees with the
quasar-background one to within $\approx25$\% at all radii, with no systematic trend. The LRG-background values lie above the quasar ones at
50--200\,kpc, but by less than 1.5$\sigma$ given their uncertainties and the stellar-light contribution at 50--100\,kpc (Sec.~\ref{sec:fglight}); in the initial data subset the excess at 100--200\,kpc reaches $2.5\sigma$ (Fig.~\ref{fig:zmatched}). Around ELGs, the ELG-background profile tracks the quasar-background one from 15 to 200\,kpc, and around BGS
galaxies the ELG-background EW at 30--50\,kpc matches the quasar-background value. At fixed foreground sample and $\rp$ the \MgII\ profiles are consistent between galaxy and quasar backgrounds over the source combinations and scales probed here (Sec.~\ref{sec:disc_gg}).

Why are galaxy backgrounds competitive despite their lower S/N? The foreground-frame \MgII\ lines fall at
background rest wavelengths of $\approx2200$--$2600$\,\AA\ for LRG\ra LRG, where LRG spectra are faint. Our LRG-background
detections are correspondingly weaker per pair. ELG backgrounds, however, are bright in the rest-frame UV, and
their high sky density makes up for the lower S/N. The LRG$\to$ELG stack at 100--200\,kpc contains 3.5 times as many pairs as the LRG$\to$QSO stack and reaches half its  ${\rm EW}/\sigma_{\rm jk}$ (Table~\ref{tab:ew}), and at 15--30\,kpc the ELG-background S/N already exceeds the quasar-background one.

\paragraph*{Clean regime and redshift matching.} Foreground-light contamination becomes important at $\theta\lesssim10''$
(Sec.~\ref{sec:res_fglight}). All LRG\ra ELG and LRG\ra LRG pairs at $\rp\geq100$\,kpc have $\theta>12''$, and about two thirds of those at
50--100\,kpc have $\theta>10''$ (Fig.~\ref{fig:consistency}). Restricting the matched filter to these pairs gives $A=\AmpCleanval$
(\SigClean), the same as for the full sample. The foreground redshift distributions of the ELG- and quasar-background pairs are nearly
identical, and the ratio of the two profiles does not change when it is measured in bins of $z_{\rm fg}$ ($A=\AmpZmatchval$;
Fig.~\ref{fig:zmatched}), so the redshift evolution of Appendix~\ref{app:zevol} does not enter the comparison. LRG-background pairs have
lower foreground redshifts, because the background LRG must lie behind the foreground within $0.4<z<1.1$. This lowers the expected
quasar-background profile only slightly, so the excess of the LRG-background EWs at 50--200\,kpc is not a redshift effect.

\subsection{Metal absorption around LRGs and ELGs toward quasars}\label{sec:res_qso}
\begin{figure*}
\includegraphics[width=\textwidth]{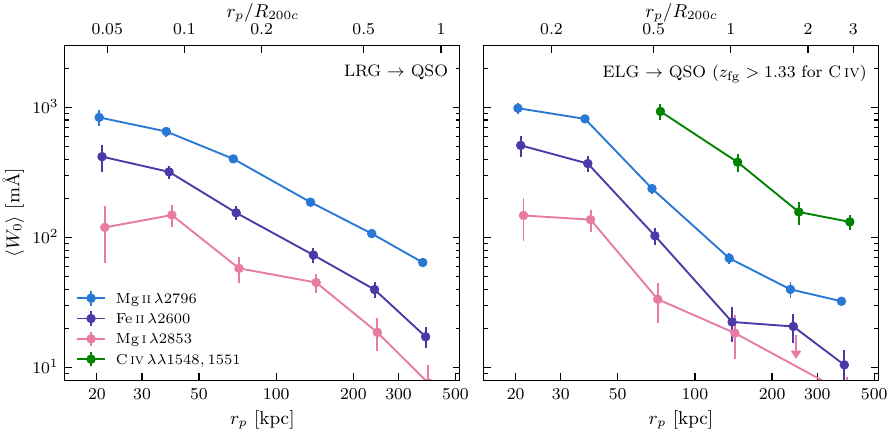}
\caption{\label{fig:ewlines}Mean rest-frame EW profiles of one representative transition per ion around LRGs (left) and ELGs (right),
measured toward background quasars: \MgII\,$\lambda2796$ (joint doublet fit), \FeII\,$\lambda2600$, \MgI\,$\lambda2853$ and the total \CIV\ doublet EW (ELGs at $z>1.33$). The principal-line EWs are listed in Table~\ref{tab:ew}, and the maximum significances of all transitions are summarized in Fig.~\ref{fig:snr}. The other \FeII\ transitions follow \FeII\,$\lambda2600$ (Table~\ref{tab:ew}).
Arrows mark $2\sigma$ upper limits. The top axis gives $\rp/R_{200c}$ for the fiducial halo masses.}
\end{figure*}

Figure~\ref{fig:stack_qso} (Appendix~\ref{app:figs}) shows the LRG\ra QSO stacks over the \FeII--\MgII--\MgI\ region. The \MgII\ doublet
is resolved and centered on $z_{\rm fg}$ in every bin, the \FeII\ lines are clearly visible out to 300\,kpc, and the control stacks are flat.
\Boryana{The EW profiles of one transition per ion around LRGs and ELGs are shown in Fig.~\ref{fig:ewlines}; the EWs of the principal lines are listed in Table~\ref{tab:ew}, and the maximum significances of all lines are summarized in Fig.~\ref{fig:snr}.} Around LRGs, the \MgII\ EW falls by an order of magnitude from 15 to 500\,kpc, and the \FeII\ lines follow the same
shape at 30--50\% of the \MgII\ amplitude. Around ELGs, \MgII\ is stronger than around LRGs within 50\,kpc but falls much more steeply. In
units of the virial radius the two profiles are much more similar (Fig.~\ref{fig:ewlines}). Around ELGs at $z>1.33$ the \CIV\ doublet is
detected in every bin from 50 to 500\,kpc (Fig.~\ref{fig:ewlines}; stacks at 50--500\,kpc in Fig.~\ref{fig:civ}). A more highly ionized phase is therefore present to
well beyond the virial radius of ELG halos.

\paragraph*{Saturation and ion ratios.} The \MgII\ doublet ratio is 1.1--1.4 at all radii out to 500\,kpc around ELGs and LRGs for the quasar-background stacks, far from the optically thin value of 2, and the galaxy-background ratios are consistent with this within their larger errors. The mean absorption is therefore dominated by saturated components even at the largest radii. The \FeII/\MgII\ ratio decreases only mildly outward around both LRGs and ELGs, while \MgI/\MgII\ remains approximately constant with radius. These ratios are typical of cool, metal-enriched absorbers. Together with the nearly constant \MgII\ doublet ratio, this suggests that the radial decline in mean \MgII\ EW is driven primarily by a decreasing incidence or covering fraction of broadly similar saturated absorbers, although changes in their column-density distribution and velocity structure cannot be excluded.

\subsection{Surface mass densities of the low ions}\label{sec:res_columns}
\begin{figure*}
\includegraphics[width=\textwidth]{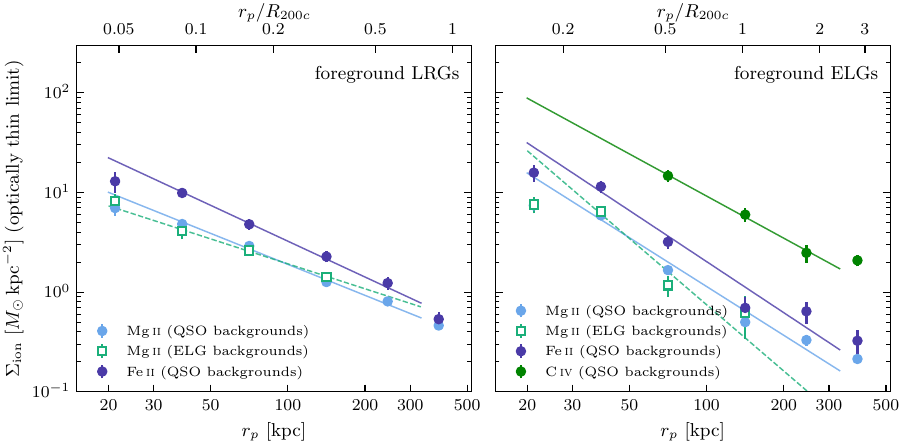}
\caption{\label{fig:columns}Mean ion surface mass densities in the optically thin limit (lower limits where the lines are saturated) around LRGs (left) and ELGs (right): \MgII\ from quasar (filled circles) and ELG (open squares) backgrounds, \FeII\ and \CIV. Lines are the power-law fits of Table~\ref{tab:fits} (solid: quasar backgrounds; dashed: ELG backgrounds).}
\end{figure*}

Figure~\ref{fig:columns} shows the linear-regime surface mass densities, i.e.\ the mean column-density profiles of Sec.~\ref{sec:columns} in mass units (lower limits where the lines are saturated), and Table~\ref{tab:fits} (Appendix~\ref{app:figs}) lists the power-law fits.
Around LRGs the linear \MgII\ column falls roughly as $\rp^{-1}$ from 25 to 500\,kpc, and the ELG-background measurement is fully
consistent with the quasar-background one. \FeII\ and \MgI\ have very similar profiles, with \MgI\ about 1.4\,dex below \MgII. Around ELGs
the profiles are steeper, with slopes of $\approx1.6$--1.7 for \MgII\ and \FeII\ (although the \MgII\ fit is poor), and the \CIV\ slope is
consistent with that of \MgII. At 100\,kpc the \MgII\ surface density is $\approx1$--$2\,M_\odot\,{\rm kpc}^{-2}$ around both samples. With doublet ratios of 1.1--1.4 (Sec.~\ref{sec:res_qso}) these are lower limits; we do not attempt to correct them for saturation, and we convert them only into the degenerate metallicity $\times$ density product of Eq.~(\ref{eq:zfn}), since the ionization fraction, the metallicity and the cool-gas fraction cannot be separated without a model.

\subsection{\texorpdfstring{Kinematics and metal absorption from the inner halo to 2\,Mpc}{Kinematics and metal absorption from the inner halo to 2 Mpc}}\label{sec:res_mpc}
\begin{figure*}
\includegraphics[width=\textwidth]{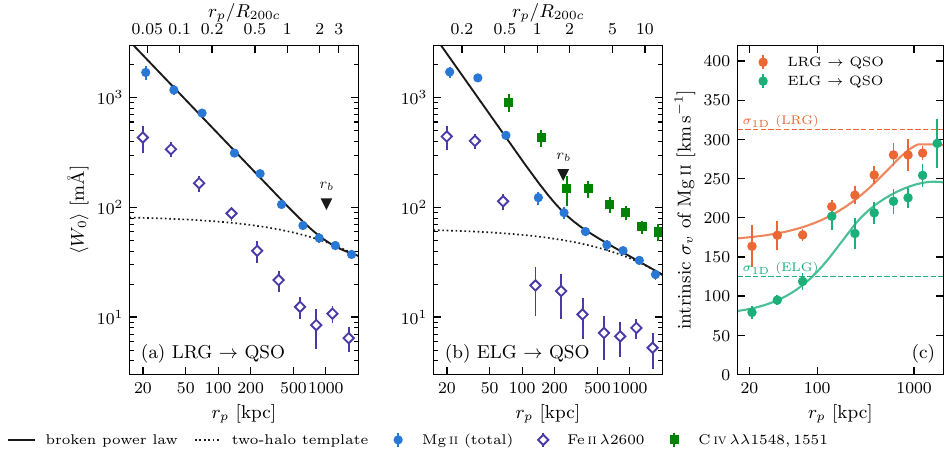}
\caption{\label{fig:mpc}Mean absorption out to 2\,Mpc toward background quasars. (a) Total \MgII\ doublet EW and \FeII\,$\lambda2600$
around LRGs. (b) The same around ELGs, and the \CIV\ doublet around ELGs at $z>1.33$. The EWs are control-subtracted. Their errors are
jackknife errors scaled by the width of the null-window distribution of each bin. Solid lines are smoothly broken power laws, with the
break radius $r_b$ marked. Dotted lines show the projected linear matter correlation function within our velocity window (the shape of
the two-halo term), normalised to the bins at $\rp\geq1$\,Mpc. Arrows mark $2\sigma$ upper limits. (c) Intrinsic velocity dispersion of
the \MgII\ doublet fits. Solid curves show a two-component model in which gas bound to the foreground halo and gas in neighboring
halos have constant (fitted) dispersions, weighted by the two-halo fraction implied by the template in panels (a) and (b). Dashed lines mark the one-dimensional virial dispersions of the fiducial halos.}
\end{figure*}

\paragraph*{Kinematics within the halo.}\label{sec:res_kin}
Around LRGs the velocity centroids are consistent with zero in every bin ($|v_0|\leq26\,\mathrm{km\,s^{-1}}$), as expected for the symmetric contributions of radial flows (Sec.~\ref{sec:kin_methods}). Around ELGs all six bins are redshifted, by $+14\pm4\,\mathrm{km\,s^{-1}}$ on average, which may reflect a small offset of the [O\,\textsc{ii}]-based redshifts relative to the absorbing gas; we do not interpret it further.

The intrinsic velocity dispersion shows different inner-halo behavior for the two samples but rises outward in both (Fig.~\ref{fig:mpc}c). Around LRGs, $\sigma_v\approx165$--$180$\,\kms\ within 100\,kpc, well below the fiducial $\sigma_{\rm 1D}=313$\,\kms, and increases to $\approx255$\,\kms\ at 300--500\,kpc. These sub-virial inner-halo motions are consistent with previous measurements around massive quiescent galaxies \citep{Nielsen2015,LanMo2018,Anand2021} and may reflect hydrodynamic interaction of cool clouds with the hot halo and/or accreting material. Around ELGs, $\sigma_v\approx80$--$120$\,\kms\ within 100\,kpc, comparable to $\sigma_{\rm 1D}=125$\,\kms, and rises to $\approx180$--$205$\,\kms\ at 100--500\,kpc. At small radii, stellar-driven outflows may contribute to the gas kinematics; previous work suggests a characteristic transition around $\sim50$\,kpc, beyond which the \MgII\ properties become increasingly similar to those around more massive halos \citep{Anand2021}. At larger radii, particularly beyond $R_{200c}$, the increasing dispersion in both samples is less likely to reflect only the dynamics of the central halo and may increasingly include absorption from neighboring halos and correlated large-scale structure, as discussed below.
\paragraph*{Mpc scales.} With quasar backgrounds retrieved out to 2\,Mpc, the LRG and ELG stacks contain several million pairs and reach statistical EW uncertainties of $\approx2$\,m\AA\ (control-subtracted; Sec.~\ref{sec:errors}; Fig.~\ref{fig:mpc}). \MgII\ is detected in every bin out to 2\,Mpc around both samples, i.e.\ to 4.5 and 14.5 virial radii around LRGs and ELGs. \FeII\,$\lambda2600$ is detected out to 2\,Mpc around LRGs, and \CIV\ in every bin out to 2\,Mpc around ELGs at $z>1.33$. At these radii the absorption is broad, and our velocity window misses about a tenth of the line; the two-halo template below is integrated over the same window, so the comparison is self-consistent.

Both profiles are steep inside and shallow outside, and a smoothly broken power law fits them much better than a single one (Table~\ref{tab:models}). The break lies at $2.3\pm1.1\,R_{200c}$ ($1.0\pm0.5$\,Mpc) around LRGs and at $1.7\pm0.5\,R_{200c}$ around ELGs, i.e.\ at one to two virial radii for halos whose masses differ by a factor of $\sim20$. Beyond the break the profiles follow the projected linear matter correlation function integrated over our velocity window, which we compute with \textsc{colossus} \citep{Diemer2018colossus} from the power spectrum of \citet{EisensteinHu1998}. This is the absorption expected from gas in halos clustered around the foreground galaxy. How the absorption divides between bound and clustered gas depends on the decomposition (Table~\ref{tab:models}). If the template is normalised to the bins beyond 1\,Mpc, it supplies half of the absorption at $\approx0.8\,R_{200c}$ around LRGs and $\approx1.5\,R_{200c}$ around ELGs. A joint fit of an inner power law and the template moves this point outward, to $\approx2\,R_{200c}$ around ELGs and beyond 2\,Mpc around LRGs. Per unit halo bias~\citep{Tinker2010} and projected matter correlation, the two-halo \MgII\ amplitude around ELGs at $z\approx1.1$ is $\mathcal{R}_{\rm 2h}\approx1.7$--4 times that around LRGs at $z\approx0.7$, depending on the decomposition (Table~\ref{tab:models}).

The velocity dispersion keeps rising beyond the virial radius, to $\approx250$--$300\,\mathrm{km\,s^{-1}}$ at 1--2\,Mpc (Fig.~\ref{fig:mpc}c). A model with two components of constant dispersion, gas bound to the foreground halo and gas in correlated neighboring halos, weighted by the two-halo fraction of the template, reproduces the rise around both samples (Table~\ref{tab:models}). In this model the bound gas has a dispersion of $\approx0.5$--$0.6\,\sigma_{\rm 1D}$, and the rise beyond $R_{200c}$ reflects the growing two-halo fraction. The largest residual ($2.7\sigma$) is around ELGs near $R_{200c}$. These conclusions inherit the model dependence of the two-halo fraction.


\ifksz\input{ksz_section}\fi

\subsection{\texorpdfstring{Low-redshift galaxies: Ca\,II, Na\,I\,D and foreground light}{Low-redshift galaxies: Ca II, Na I D and foreground light}}\label{sec:res_fglight}
Around BGS galaxies ($z\lesssim0.3$) we detect \CaII\ K and \NaI~D at 15--30\,kpc toward quasars (Table~\ref{tab:fglight}), together
with \MgII\ at 15--300\,kpc for BGS galaxies at $z>0.29$. These lines show no accompanying stellar features, and \CaII\ K is still seen at a
suggestive level at 30--50\,kpc. We
interpret them as absorption by the cool interstellar and circumgalactic gas of low-redshift galaxies, as measured with SDSS
\citep{ZhuMenard2013}.

With LRG and ELG backgrounds, the same bins show much larger \CaII\ EWs (Table~\ref{tab:fglight}; Fig.~\ref{fig:fglight}). The stacked spectra also show the G band, \MgI\,b, and H$\delta$ in absorption, together with [\textsc{Oii}] and H$\alpha$ emission, all at $z_{\rm fg}$. These features indicate contamination from foreground-galaxy light. Consistent with this interpretation, restricting the sample to $\theta>10''$ removes the \CaII\ and \NaI\ D signals. Toward quasars, \CaII\ K also weakens at $\theta>10''$, but at fixed $\rp$ this cut selects lower-redshift foregrounds, so it does not isolate foreground light there. We therefore conclude that foreground-galaxy light contributes at the per cent level to background-galaxy spectra at $\theta\lesssim10''$. This is an important systematic for galaxy--galaxy absorption measurements at small separations.

Foreground-light contamination may also affect the BGS\ra ELG \MgII\ detection at 30--50\,kpc, where the G band and [\textsc{Oii}] emission are marginally detected. However, BGS stellar emission is relatively weak near the foreground-frame \MgII\ wavelength compared with the ELG continuum, so the expected contamination is smaller than for \CaII\ and \NaI. The $\theta>10''$ subsample cannot provide a direct test because it consists mainly of BGS galaxies at $z<0.29$, where \MgII\ falls outside the spectral coverage.

For ELG\ra ELG, all pairs within 50\,kpc have $\theta<10''$. Foreground-light leakage could therefore introduce interstellar \MgII\ absorption from the foreground ELGs. Marginal [\textsc{Oii}] emission at $z_{\rm fg}$ in the 30--50\,kpc bin suggests that the \MgII\ measurements within 50\,kpc may contain such a contribution. For LRG\ra LRG, template fits to the stellar features bound the stellar contribution to the \MgII\,$\lambda2796$ EW to $\approx0.1$\,\AA\ at
50--100\,kpc and less at larger radii (initial subset; Sec.~\ref{sec:tests}). Toward quasars it is below 0.01\,\AA.

\input{fglight.tex}

\begin{figure*}
\includegraphics[width=\textwidth]{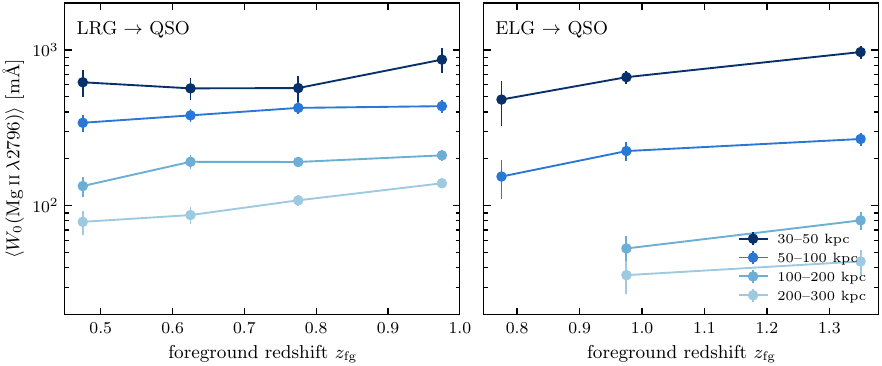}
\caption{\label{fig:zevol}\MgII\,$\lambda2796$ EW versus foreground redshift in bins of impact parameter, around LRGs (left) and ELGs (right) toward quasars, measured on the initial data subset (Sec.~\ref{sec:tests}). Error bars are jackknife $1\sigma$ uncertainties.}
\end{figure*}

\section{Validation}\label{sec:tests}
\paragraph*{Data used for the validation tests.} The injection--recovery, reversed-pair, redshift-split and NGC/SGC tests were run
on an initial subset of the data. This subset contains about 40\% of the backgrounds, retrieved within smaller radii. It
contains all quasar-background pairs within 300\,kpc of LRGs and ELGs, which are identical in the two data sets. The null-window,
control and $\theta>10''$ tests use the full sample.

\paragraph*{Null distributions.} The S/N distributions of the line-free null windows, of the control stacks at the positions of all lines
and of the reversed-pair test described below are all consistent with the unit Gaussian in their cores, with standard deviations of
1.03--1.16. The tails come almost entirely from stacks with red LRG and BGS backgrounds (LRG\ra LRG, ELG\ra LRG, LRG\ra BGS and BGS\ra BGS). In these stacks, mismatches between the redrock model and the stellar features of the background, together with sky residuals at fixed observed wavelength, reach the level of the statistical noise. They appear equally in the data and the controls. The largest control excursions are in
BGS\ra BGS at 30--50\,kpc (\CaII\ K and H$\alpha$) and in LRG\ra LRG at 200--300\,kpc (H$\beta$). None of our robust metal-line detections is
among them, and the control criterion of Sec.~\ref{sec:errors} excludes such features from the detection lists.

\paragraph*{Reversed pairs.} We stacked the foreground LRG spectra at the redshifts of their \emph{background} partners.
A foreground cannot absorb the light of a source in front of it, so this stack contains no physical signal. It shares with
the real stacks all pair-selection effects, all effects of the spectral model at fixed observed wavelength, and any
correlation between the two fibers. The reversed \MgII\ EWs are consistent with zero in every bin, with uncertainties below 10\% of the measured EWs.

\paragraph*{Injection--recovery.} The transfer functions of Sec.~\ref{sec:inj} imply that our quasar-background EWs may be low by up to $\approx8\%$ for \FeII\ and \CaII;\ for galaxy backgrounds the recovery is consistent with unity (slightly larger than unity for ELG\ra ELG $\lambda2796$).

\paragraph*{Split tests.} We repeated the stacks separately for the northern and southern Galactic caps and for pairs with
$\theta>10''$; the redshift split is discussed in Sec.~\ref{sec:res_gal} and Appendix~\ref{app:zevol}. The differences between the northern and southern caps are consistent with noise. With $\theta>10''$ the quasar-background \MgII\ EWs change by less than $2\sigma$, and the galaxy-background \MgII\ detections around LRGs persist at 50--100\,kpc ($6.0\sigma$ toward ELGs and $3.6\sigma$ toward LRGs). For ELG\ra ELG at 50--100\,kpc the cut removes more than half of the pairs, and the remaining EW is lower than for the full sample by $\approx2\sigma$.

\section{Discussion}\label{sec:discussion}

\subsection{Galaxy--galaxy absorption as a CGM probe}\label{sec:disc_gg}
Our results show that, at DESI scale, galaxies are fully viable background sources for statistical CGM absorption
measurements. Previous metal-line measurements with galaxy background sources used one to a few thousand pairs
(Sec.~\ref{sec:intro}). The closest analog to our stacks at $z<1$ is the zCOSMOS study of \citet{Bordoloi2011}, which found strong
\MgII\ around blue galaxies but only weak absorption around red ones. Our galaxy-background stacks contain \NggPairs\ pairs and detect
\MgII\ around massive quiescent galaxies at \SigLRGgal. Galaxy backgrounds have three advantages and three costs, which we discuss in turn.

First, galaxy--galaxy pairs outnumber galaxy--quasar pairs by factors of 3--5 (ELG backgrounds) for massive
foregrounds, and by a factor of $\approx7$ for low-redshift foregrounds (Fig.~\ref{fig:sample}). They are most numerous exactly at the small
impact parameters where quasar pairs are scarce. Because the error budget is dominated by sightline-to-sightline scatter (Sec.~\ref{sec:errors}), which more sightlines reduce regardless of the S/N per spectrum, the ELG-background stack already outperforms the quasar one at 15--30\,kpc (Sec.~\ref{sec:res_gal}; Table~\ref{tab:ews}). With DR2 and the full DESI sample, galaxy backgrounds will increasingly dominate the statistical power at the smallest impact parameters.

Second, a background galaxy illuminates a $\sim$1--2$''$ patch, i.e.\ $\sim$10\,kpc at the foreground, rather than a pencil beam. The mean EW is an area average of the absorption and is relatively insensitive to beam size. The agreement between the galaxy- and quasar-background mean profiles (Fig.~\ref{fig:consistency}) is therefore expected. MUSE observations of extended background galaxies reach the same conclusion \citep{MEGAFLOW14}. Because \MgII\ absorbers are coherent on kpc scales \citep{Rubin2018b,Lopez2018,MEGAFLOW14}, the two kinds of sightlines should differ in the distribution of EWs but not in its mean. Comparing the EW distributions of the two kinds of sightlines, rather than only their means, could therefore constrain the small-scale structure of the absorbing gas.

Third, galaxy and quasar backgrounds have different continua, emission lines and
redshift-error distributions. Their agreement is therefore a strong test of the spectral-normalization pipeline.

The costs are (i) lower S/N per spectrum in the rest-frame UV of red backgrounds; (ii) contamination by
foreground light at $\theta\lesssim10''$; and (iii) the need for a good continuum model of the background, for which the redrock best fits
suffice for \MgII\ and \FeII. Foreground light is diagnosed by stellar features at $z_{\rm fg}$. Stacks of DESI fibers placed 5--20$''$ from BGS
and LRG galaxies show [\textsc{Oii}] emission and \CaII\ H\&K absorption at the foreground redshift \citep{Wang2024DM}, which independently confirms
that foreground light reaches fibers at these separations. Part of the nebular emission may come from the CGM itself \citep{Zhang2016Halpha}.
The stellar G band and \MgI\,b cannot.

\subsection{Comparison with previous measurements}\label{sec:disc_lit}
\paragraph*{Amplitude and evolution around LRGs.} Around DESI DR1 LRGs, \citet{WuLi2026} measures a mean \MgII\ doublet EW that is similar to ours at 15--30\,kpc but smaller at
0.75--1\,Mpc (Sec.~\ref{sec:res_mpc}). At these radii the absorption is broad
($\sigma_v\approx250$--300\,\kms), so the result depends on the velocity window. The covering fraction of cool gas around LRGs rises with redshift \citep{Chang2025}, and the
\MgII\ absorption around ELGs is stronger at $z>1$ \citep{Wu2025}. Our stacks show both trends at $\rp\geq50$\,kpc (Fig.~\ref{fig:zevol}, Appendix~\ref{app:zevol}). Reference~\citep{WuLi2026}
instead finds stronger absorption at lower redshift in the innermost bins. Our 30--50\,kpc bin shows no evolution. The two results can be
reconciled if the evolution is weaker at small radii than at large ones, or reversed there.

\paragraph*{Profile shapes and gas phases.} The steeper profile and larger central EWs around ELGs than around LRGs agree with SDSS and
DESI measurements \citep{LanMo2018,Anand2021,Chen2025DESI}. Around DESI DR2 ELGs at $z\approx1.5$ \CIV\ is more extended than \MgII\
\citep{Lan2025}. The same holds around galaxies at $z\approx2$--2.6 probed with background galaxies \citep{MendezHernandez2022,Prusinski2025}.
DESI multiphase stacks find more generally that cooler phases are more centrally concentrated \citep{Kong2026}. Our \CIV\ column profile
around ELGs has a slope consistent with that of \MgII\ (Table~\ref{tab:fits}). This is consistent with, but does not require, a more extended high-ionization
phase. The low ions track each other closely (Sec.~\ref{sec:res_qso}); in particular, Fe\,\textsc{ii}\,$\lambda2600$/Mg\,\textsc{ii}\,$\lambda2796$ decreases only mildly outward. A steeper radial decline of this ratio was found in median composites of eBOSS ELG--quasar pairs \citep{LiJ2025}, and an enhanced ratio within $0.2R_{\rm vir}$ of DESI
ELGs \citep{Lan2025}. Because both lines are saturated, a change in their EW ratio can reflect a change in the velocity structure of the
absorbers as well as in abundance or ionization.

\paragraph*{Kinematics.} The sub-virial dispersion around LRGs agrees with SDSS measurements \citep{LanMo2018,Anand2021} and with the absence of fingers of god in the \MgII--galaxy cross-correlation \citep{Zu2021}. Around ELGs the dispersion increases with radius and exceeds the virial value beyond $R_{200c}$, as in the DR2 ELG measurement \citep{Lan2025}.

\paragraph*{Mpc scales.} Around SDSS LRGs, the mean \MgII\ absorption changes from one-halo to two-halo behavior near 1\,Mpc \citep{Zhu2014}.
This matches our break radius of $1.0\pm0.5$\,Mpc. DESI stacks around ELGs \citep{Wu2025} and brightest cluster galaxies \citep{ZhuR2026}
extend to 10--15\,Mpc. Around BCGs, the cool gas is suppressed within 200\,kpc relative to field galaxies but shows an excess from 200\,kpc
to 10\,Mpc. Around massive SDSS galaxies, absorbers extend to 20\,Mpc and to velocity offsets that have been argued to require mechanical AGN
feedback \citep{Kauffmann2017}. Our measurement adds break radii in units of the virial radius for two very different halo populations, and
the dispersion of the absorbing gas across the one-halo--two-halo transition.

\subsection{Physical picture: phases, extent and feedback}\label{sec:disc_phys}
The \MgII-bearing gas around LRGs has a shallow projected profile, falling roughly as $\rp^{-1}$ out to $\approx R_{200c}$. It is
dominated by saturated components at all radii, its \MgI/\MgII\ ratio does not change with radius, its \FeII/\MgII\ ratio declines only mildly outward, and its kinematics are sub-virial, with a bound-gas dispersion of about half the virial value in the two-component model of Sec.~\ref{sec:res_mpc}.
This favors a population of cool clouds distributed throughout the halo, for example condensing from the hot halo or stripped from satellites, rather than outflows from the quiescent central galaxy \citep{Huang2016,Nelson2020,Anand2021}.
Around ELGs the profile is steeper and the central EWs are larger. Strong \CIV\ is present in and far beyond the halos of these
star-forming galaxies, which points to multiphase, outflow-enriched gas \citep{LanMo2018,Lan2025}. Photoionization modeling of the \MgI/\MgII\ ratio presented here, together with \CIV\ and \MgII\ measured in matched samples, could constrain the ionization state and metallicity of the gas; we do not attempt it here, so Eq.~(\ref{eq:zfn}) constrains only their product with the gas density.

The Mpc-scale stacks add three results that bear on feedback. First, metal-enriched halo gas extends to at least the virial radius. The profiles flatten at one to two virial radii for both samples, while the inferred transition to two-halo-dominated absorption occurs at roughly $R_{200c}$ or farther out depending on the decomposition (Sec.~\ref{sec:res_mpc}). This is consistent with efficient metal transport by galactic outflows and other environmental processes over the galaxies' histories. The break radii are too uncertain, and the decomposition too model dependent, to determine whether the one-halo gas terminates at a physical halo boundary such as the splashback radius, expected at $\approx1$--$1.5R_{200m}$ \citep{DiemerKravtsov2014,More2015}, or $\approx1.1$--$1.8R_{200c}$ at these redshifts.

Second, high velocities beyond the virial radius are consistent with two-halo gas. The rise of the velocity dispersion beyond $R_{200c}$
(Sec.~\ref{sec:res_kin}) is reproduced by the growing contribution of absorbers in correlated neighboring halos, whose velocity spread reflects
large-scale motions. \Boryana{In this model the bound gas keeps a constant dispersion of $\sigma_{\rm 1h}\approx0.54$ and $0.60\,\sigma_{\rm 1D}$ around LRGs and ELGs; around ELGs, the higher measured inner values ($0.64$--$0.96\,\sigma_{\rm 1D}$) and the outward rise both reflect the growing two-halo contribution, so outflows are not required at those radii.} A $2.7\sigma$ excess above the model around ELGs at
$\approx R_{200c}$ could indicate outflows; stacking by galaxy
orientation could test this.

Third, the two-halo absorption differs between the LRG and ELG samples. The ELG/LRG two-halo ratio, $\mathcal{R}_{\rm 2h}\approx1.7$--4 (Sec.~\ref{sec:res_mpc}), is consistent with the known redshift evolution of strong \MgII\ absorbers and the cosmic star-formation rate \citep{Menard2011}, although differences in galaxy population and halo mass may also contribute. The detection of \CIV\ around ELGs out to 2\,Mpc further shows that highly ionized, metal-enriched gas extends into the large-scale environments of star-forming galaxies.

\subsection{Limitations and outlook}
Our analysis has four main limitations. First, we use the redrock best fits as continuum models, and their PCA templates do not always reproduce stellar and nebular
features in detail. A physically motivated continuum model (e.g.\ FastSpecFit; \citealt{Moustakas_fastspecfit,Moustakas_fastspecfit2026}) would reduce
residuals for ELG and LRG backgrounds.

Second, we retrieved all galaxy-background pairs within $\rp^{\max}$ (Table~\ref{tab:pairs}) but none beyond it,
such as LRG\ra ELG pairs at 200--500\,kpc and BGS\ra galaxy pairs beyond 50\,kpc. These pairs, and DR2, will increase the
galaxy-background S/N by factors of several and allow galaxy-background measurements of the two-halo regime.

Third, our two-halo template uses linear theory and fixed fiducial halo biases. A halo-model treatment with
nonlinear clustering, redshift-space distortions and the absorber bias would turn the break radii and two-halo amplitudes into physical
constraints.

Finally, we did not split the foregrounds by stellar mass, star-formation rate, environment or
orientation. All of these are straightforward with the DESI value-added catalogs and imaging.

\section{Conclusions}\label{sec:conclusions}
Using $\approx 1.8\times 10^6$ DESI DR1 background spectra divided by their redrock model fits and stacked in the rest frames of
$\approx10^6$ foreground LRGs, ELGs and BGS galaxies, we detected CGM absorption with \emph{galaxy} background sources at high significance. \MgII\ around LRGs is detected at \SigLRGgal\ with
background ELGs and LRGs, with an amplitude \AmpLRGgal\ times that toward quasars. The agreement holds for pairs free of foreground-light
contamination and at matched foreground redshift. \MgII\ is also detected around ELGs and around BGS galaxies with background ELGs, and \FeII\ around LRGs and ELGs with background ELGs. To our knowledge, this is the first measurement of CGM metal absorption with DESI galaxy spectra as
background sources, and the largest galaxy--galaxy metal-absorption sample to date.
\begin{itemize}

\item We identified foreground light as the dominant systematic of galaxy--galaxy stacks at $\theta\lesssim10''$, and showed how to
diagnose it with stellar features at $z_{\rm fg}$ and with cuts in angular separation.

\item Using the quasar-background stacks as reference profiles, we measured \MgII\ around LRGs and ELGs in every bin from 15 to 500\,kpc, together with \FeII, \MgI\ and, around ELGs, \CIV\ over most of this range. Inside $2R_{200c}$, the linear-regime surface densities fall roughly as $\rp^{-1}$ around LRGs and more steeply around ELGs. On larger scales, we traced \MgII\ out to 2\,Mpc around both samples, \FeII\ to 2\,Mpc around LRGs, and \CIV\ to 2\,Mpc around ELGs. The profiles
flatten into the two-halo regime at one to two virial radii for both LRGs and ELGs. The velocity dispersion of the gas rises from sub-virial (LRGs) and near-virial (ELGs) values in the inner halo to $\approx250$--300\,\kms\ at Mpc scales, consistent with an increasing contribution of absorption in
correlated neighboring halos.

\item We also recovered, with the DESI samples, results established with quasar sightlines, namely steeper and stronger inner \MgII\ profiles around
ELGs than around LRGs, sub-virial gas kinematics around LRGs ($\sigma_v\approx165$--180\,\kms\ within 100\,kpc, with no net velocity
offset), and a tentative increase of \MgII\ absorption with redshift around LRGs and ELGs (Appendix~\ref{app:zevol}). Per unit halo bias, the two-halo absorption is 1.7--4
times stronger around ELGs at $z\approx1.1$ than around LRGs at $z\approx0.7$, depending on the decomposition.

\end{itemize}

\ifksz Finally, we compared the low-ion columns with the kSZ electron columns of DESI\,$\times$\,ACT. For a generalized NFW electron profile, the \MgII-to-electron column ratio around
LRGs falls from \KSZmgInner\ at 15--50\,kpc to \KSZmgMid\ at 300--500\,kpc and is consistent with a constant value to 2\,Mpc, \Boryana{where the electron column relies on the extrapolated GNFW profile}. Because the two probes trace different
gas phases, this is an empirical comparison of profile shapes, not a metallicity measurement.
\fi


\section*{Acknowledgements}

\Boryana{We thank Simone Ferraro for discussions on combining the metal absorption measurements with kSZ data.} We thank Selim Hotinli, Richard McMahon and Hiranya Peiris for fruitful conversations.

This research used data obtained with the Dark Energy Spectroscopic Instrument (DESI). DESI construction and operations is managed by the Lawrence Berkeley National Laboratory. This material is based upon work supported by the U.S. Department of Energy, Office of Science, Office of High-Energy Physics, under Contract No. DE–AC02–05CH11231, and by the National Energy Research Scientific Computing Center, a DOE Office of Science User Facility under the same contract. Additional support for DESI was provided by the U.S. National Science Foundation (NSF), Division of Astronomical Sciences under Contract No. AST-0950945 to the NSF’s National Optical-Infrared Astronomy Research Laboratory; the Science and Technology Facilities Council of the United Kingdom; the Gordon and Betty Moore Foundation; the Heising-Simons Foundation; the French Alternative Energies and Atomic Energy Commission (CEA); the National Council of Humanities, Science and Technology of Mexico (CONAHCYT); the Ministry of Science and Innovation of Spain (MICINN), and by the DESI Member Institutions: \href{https://www.desi.lbl.gov/collaborating-institutions}{www.desi.lbl.gov/collaborating-institutions}. The DESI collaboration is honored to be permitted to conduct scientific research on I’oligam Du’ag (Kitt Peak), a mountain with particular significance to the Tohono O’odham Nation. Any opinions, findings, and conclusions or recommendations expressed in this material are those of the author(s) and do not necessarily reflect the views of the U.S. National Science Foundation, the U.S. Department of Energy, or any of the listed funding agencies.

The initial analysis code was written by A.A. and was further developed and checked by B.H. with the help of Claude Opus 5.5 (Anthropic). The same tool was used to check and edit the manuscript. The authors verified all results and take full responsibility for this work.

\section*{Data Availability}

The DESI DR1 spectra and large-scale-structure catalogs used in this work are public \citep{DESIDR1} and available at \url{https://data.desi.lbl.gov/doc/releases/dr1/}. 




\bibliographystyle{mnras}
\bibliography{sorted_refs} 




\appendix

\section{Redshift evolution}\label{app:zevol}
Splitting the foregrounds into redshift bins (Fig.~\ref{fig:zevol}), the \MgII\ absorption around LRGs increases with
redshift, most clearly at $\rp\geq50$\,kpc (the 30--50\,kpc bin is flat within its errors). At 100--300\,kpc it rises by 60--80\% from the lowest to the highest redshift bin. Around ELGs, \MgII\ likewise grows from
$z\approx0.8$ to $z\approx1.4$. This evolution explains why our sample-averaged amplitudes around LRGs are somewhat higher
than SDSS measurements at $z\approx0.5$ \citep{Zhu2014,Huang2016}: at matched redshift ($0.40<z<0.55$) our values fall in the
range reported there. We compare this trend with other DESI measurements in Sec.~\ref{sec:disc_lit}. We cannot yet exclude a
contribution from systematics that scale with observed wavelength, or from evolution of the LRG selection with redshift. These stacks
use the initial data subset (Sec.~\ref{sec:tests}), which contains all quasar-background pairs within 300\,kpc.

\section{Supplementary figures and tables}\label{app:figs}
\begin{figure*}
\centering
\includegraphics[width=0.85\textwidth]{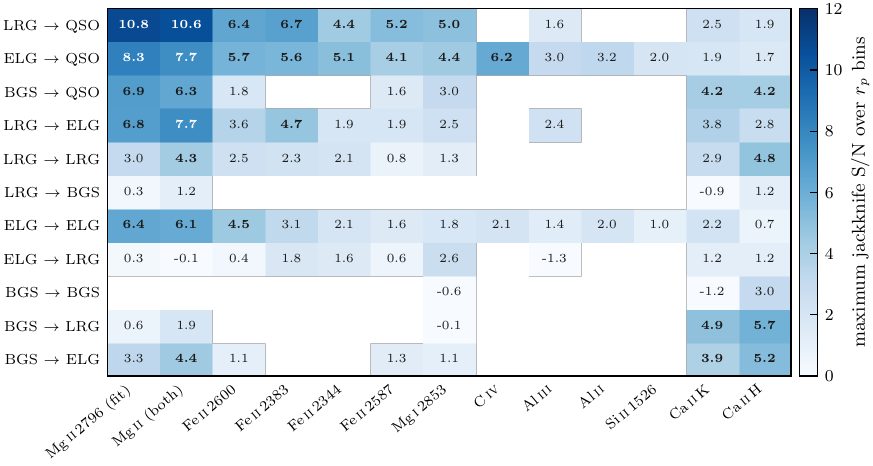}
\caption{\label{fig:snr}Maximum Gaussian-equivalent jackknife S/N over $\rp$ bins for every line (columns) and
foreground\ra background combination (rows). Bold: at least one $\rp$ bin is a robust detection (Sec.~\ref{sec:errors}).
\CaII\ signals at small $\rp$ with galaxy backgrounds are dominated by foreground light (Sec.~\ref{sec:res_fglight}). \Boryana{Blank cells: no $\rp$ bin has $K_{\rm eff}\geq15$ and $\geq80\%$ coverage of the line window.}}
\vspace{1.5em}
\includegraphics[width=0.78\textwidth]{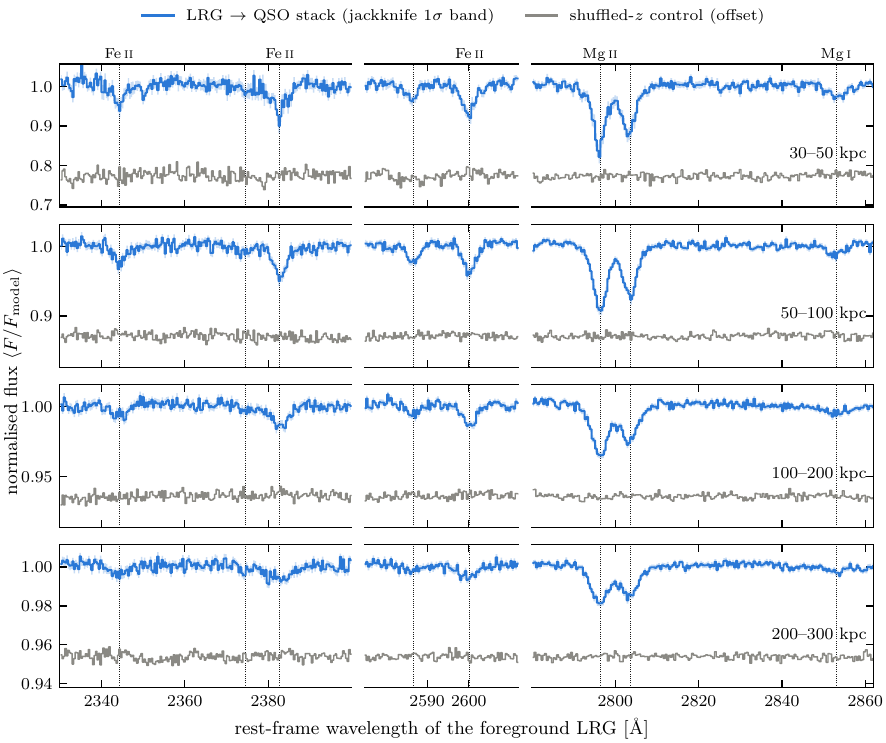}
\caption{\label{fig:stack_qso}Mean normalised flux of background quasars in the rest frame of foreground LRGs
(LRG\ra QSO) in four bins of impact parameter, around the \FeII\ $\lambda\lambda2344$--2383, \FeII\ $\lambda\lambda2587,2600$
and \MgII\ $\lambda\lambda2796,2803$ / \MgI\ $\lambda2853$ lines (dotted lines). Shaded bands are jackknife $1\sigma$ uncertainties.
The gray curves are the shuffled-redshift control stacks, offset for clarity.}
\end{figure*}

\begin{figure*}
\centering
\begin{minipage}[c]{0.42\textwidth}\centering
\includegraphics[width=0.9\linewidth]{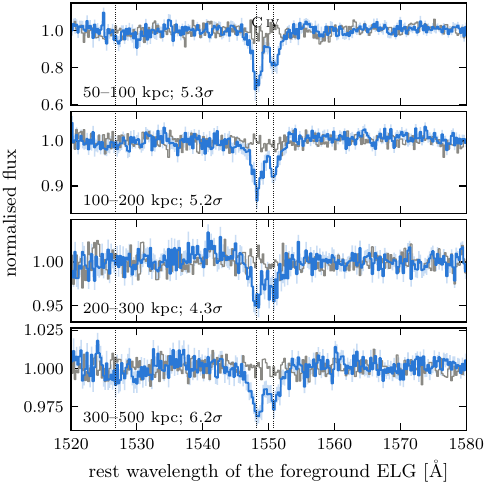}
\caption{\label{fig:civ}\CIV\ $\lambda\lambda1548,1551$ absorption around ELGs at $1.33<z<1.6$ measured toward background
quasars (ELG\ra QSO), with shuffled-redshift controls (gray). Dotted lines mark \CIV\ and \textsc{Si\,ii}\,$\lambda1526$.}
\end{minipage}\hfill
\begin{minipage}[c]{0.55\textwidth}
\centering\input{fits.tex}
\end{minipage}\par
\vspace{0.6em}
\includegraphics[width=0.74\textwidth]{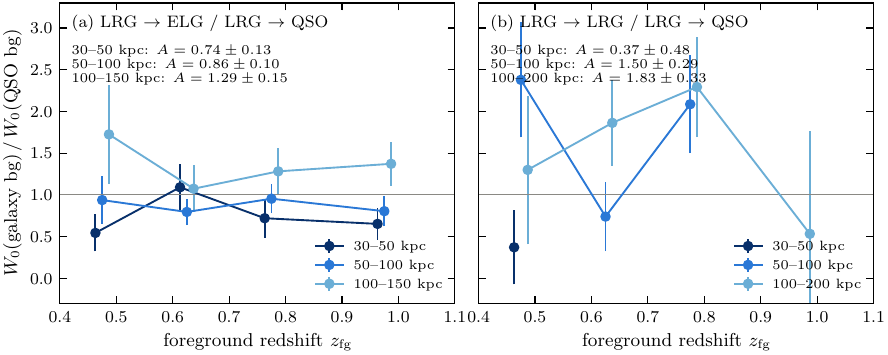}
\caption{\label{fig:zmatched}Ratio of the total \MgII\ doublet EW measured with galaxy backgrounds to that measured with quasar
backgrounds around LRGs, in four bins of foreground redshift and three bins of impact parameter (initial data subset; the
ELG-background 100\,kpc bin covers 100--150\,kpc and the LRG-background one 100--200\,kpc, which is why the former exceeds unity).
$A$ is the one-amplitude matched filter over the four redshift bins. (a) ELG backgrounds; (b) LRG backgrounds.}
\vspace{0.6em}
\includegraphics[width=0.74\textwidth]{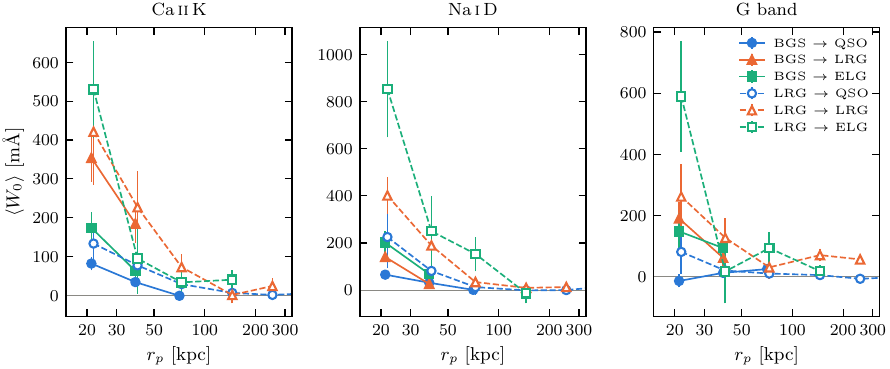}
\caption{\label{fig:fglight}\CaII\ K, \NaI\ D and the stellar G band around BGS (filled) and LRG (open) foregrounds, measured
toward quasars, LRGs and ELGs. Signals seen only with galaxy backgrounds at $\rp\lesssim50$\,kpc, and accompanied by the G
band, trace foreground light entering the background fiber.}
\end{figure*}

Figures~\ref{fig:snr}--\ref{fig:fglight} and Tables~\ref{tab:fits}--\ref{tab:models} show the significance summary, the example quasar-background stacks, the C\,\textsc{iv} stacks, the redshift-matched comparison of galaxy and quasar backgrounds, the foreground-light diagnostics, the power-law fits, the EWs of the principal lines and the Mpc-scale and kSZ model fits discussed in Sec.~\ref{sec:results}. The line ratios (Sec.~\ref{sec:res_qso}), the velocity centroids and dispersions (Sec.~\ref{sec:res_mpc}), the injection--recovery transfer functions (Sec.~\ref{sec:inj}) and the null tests (Sec.~\ref{sec:tests}) are described in the text.

\input{ew.tex}

\input{halofits.tex}

\clearpage
\bsp	
\label{lastpage}
\end{document}

%% file: numbers.tex
\newcommand{\NfgUsed}{$1.0\times10^{6}$}
\newcommand{\NggPairs}{$6.4\times10^{5}$}
\newcommand{\NbgAll}{$1.8\times10^{6}$}
\newcommand{\NlrgGal}{$2.0\times10^{5}$}
\newcommand{\SigLRGgal}{$15\sigma$}

\newcommand{\AmpLRGgal}{$0.93\pm0.06$}
\newcommand{\AmpLRGgalval}{0.93\pm0.06}

\newif\ifksz
\ksztrue

\newcommand{\KSZmgInner}{$(5.8\pm0.7)\times10^{-8}$}
\newcommand{\KSZmgMid}{$(1.8^{+0.3}_{-0.2})\times10^{-8}$}

\newcommand{\KSZmgInnerBGS}{$(1.2^{+0.6}_{-0.5})\times10^{-7}$}

\newcommand{\AmpCleanval}{0.95\pm0.07}

\newcommand{\SigClean}{$13\sigma$}

\newcommand{\AmpZmatchval}{0.97\pm0.06}

%% file: pairs.tex
\begin{table*}
\centering
\caption{\label{tab:pairs}Foreground--background pairs used in the stacks
($\Delta v>10^4$\,km\,s$^{-1}$, $\theta>3''$, background spectrum retrieved and passing the redshift-consistency check),
per bin of physical impact parameter $r_{p}$ [kpc]. The last column gives the maximum $r_p$ out to which backgrounds were retrieved.}
\setlength{\tabcolsep}{10pt}\begin{tabular}{cccccccc}
fg$\rightarrow$bg & 15--30 & 30--50 & 50--100 & 100--200 & 200--300 & 300--500 & $r_{p}^{\max}$\\ \hline
LRG$\rightarrow$QSO & 225 & 1,011 & 5,030 & 21,529 & 41,673 & 171,548 & 500\\
ELG$\rightarrow$QSO & 134 & 829 & 3,835 & 15,704 & 27,867 & 116,266 & 500\\
BGS$\rightarrow$QSO & 15,386 & 38,040 & 179,569 & 712,746 & 1,182,429 & -- & 300 \\
LRG$\rightarrow$LRG & 597 & 1,876 & 8,114 & 30,807 & 55,048 & -- & 300\\
LRG$\rightarrow$ELG & 1,063 & 4,090 & 19,116 & 76,412 & -- & -- & 200\\
ELG$\rightarrow$ELG & 434 & 2,201 & 10,763 & 42,453 & -- & -- & 200\\
ELG$\rightarrow$LRG & 18 & 94 & 498 & 1,958 & 3,575 & 12,463 & 500\\
LRG$\rightarrow$BGS & 3 & 2 & 17 & 41 & 86 & 239 & 500\\
BGS$\rightarrow$BGS & 31,764 & 85,242 & -- & -- & -- & -- & 50\\
BGS$\rightarrow$LRG & 32,173 & 75,476 & -- & -- & -- & -- & 50\\
BGS$\rightarrow$ELG & 42,441 & 102,006 & -- & -- & -- & -- & 50\\
\end{tabular}
\end{table*}

%% file: ksz_section.tex
\subsection{Comparison with the kSZ electron-column profile}\label{sec:res_ksz}
\begin{figure*}
\centering
\includegraphics[width=\textwidth]{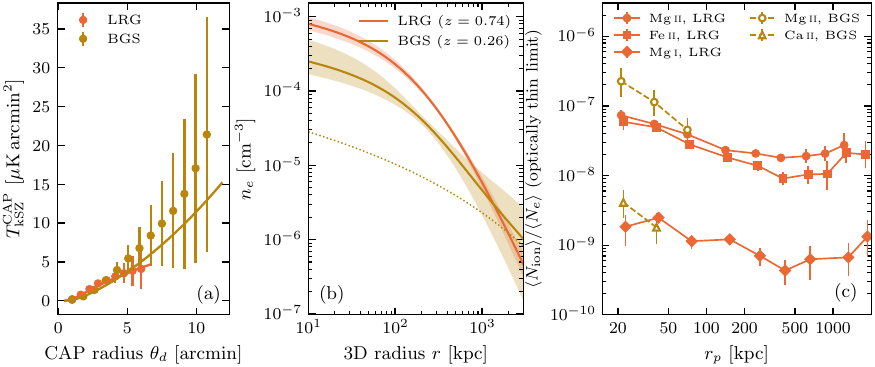}
\caption{\label{fig:ksz}(a) Kinematic Sunyaev--Zel'dovich (kSZ) CAP profiles of DESI DR2 LRGs and BGS galaxies \citep{KSZLRG2026,KSZBGS2026}, with our GNFW one-halo plus rescaled two-halo fits. (b) The model-inferred three-dimensional electron-density profiles, with the two-halo term alone (dotted) and \Boryana{68\% profile-likelihood bands}. (c) The ratio of the linear (optically thin) ion columns measured here to the annulus-averaged electron column implied by the kSZ fits, $\langle N_{\rm ion}\rangle/\langle N_e\rangle$. \Boryana{Error bars are 68\% profile-likelihood intervals that include the ion-column and kSZ uncertainties.} See Sec.~\ref{sec:res_ksz} for its interpretation.}
\end{figure*}

The absorption stacks measure the columns of low ions in the cool ($T\sim10^4$\,K) phase. The kSZ effect measures the electron
column of all the ionized gas, which is dominated by the volume-filling warm--hot phase. The ratio of the two is therefore the column of
a given ion per free electron: it combines the fraction of the gas in the cool absorbing phase, its metallicity and the ionization
fraction of the ion, and none of these can be separated without a model that connects the phases. We present the ratio as an empirical
comparison of the radial shapes of the two profiles.

We take the DESI DR2 $\times$ ACT kSZ measurements for LRGs \citep{KSZLRG2026} and for the BGS\_BRIGHT galaxies with $M_r<-20.2$ \citep{KSZBGS2026}. They are given as
compensated-aperture-photometry (CAP) profiles: the mean kSZ temperature in a disk of radius $\theta_d$ minus that in the surrounding ring out to $\sqrt2\theta_d$. Because the CAP basis does not fix the profile at large radii, we fit a smooth physical model and convert it into annulus averages in our $r_p$ bins. The model is a generalized NFW (GNFW) gas profile \citep{Amodeo2021}

\begin{equation}
\rho_{\rm gas}(r) = f_b\,\rho_{\rm cr}(z)\,C\,(x/x_c)^{\gamma_{\rm g}}\left[1+(x/x_c)^{\alpha_{\rm g}}\right]^{-(\beta_{\rm g}+\gamma_{\rm g})/\alpha_{\rm g}},
\label{eq:gnfw}
\end{equation}

where $x=r/R_{200c}$, $f_b=\Omega_b/\Omega_m$ is the cosmic baryon fraction, $\rho_{\rm cr}(z)$ is the critical density, and we fix $\alpha_{\rm g}=1$, $\gamma_{\rm g}=-0.2$ and $x_c=0.5$. We add a linear two-halo term,

\begin{equation}
\rho_{\rm 2h}(r)=A_{\rm 2h}\,f_b\,\bar\rho_m\,b\,\xi_{\rm lin}(r),
\label{eq:twohalo}
\end{equation}

where $\bar\rho_m(z)$ is the mean matter density, $b$ the linear halo bias \citep{Tinker2010} and $\xi_{\rm lin}$ the linear matter correlation function; amplitude $A_{\rm 2h}$ is free because linear theory underestimates the clustering on these scales. Both samples use $M_{200m}=10^{13.2}h^{-1}M_\odot$ at the mean redshift of each kSZ sample, \Boryana{close to our fiducial LRG mass and, for BGS galaxies, the mean mass of the (brighter) kSZ sample \citep{KSZBGS2026}}. We convert to electrons with $\mu_e=1.14$. The model is projected, convolved with the ACT beam and CAP-filtered, and $C$, $\beta_{\rm g}$ and $A_{\rm 2h}$ are fitted to the CAP data with their covariance (Fig.~\ref{fig:ksz}a; Table~\ref{tab:models}). \Boryana{Because the LRG two-halo amplitude lies at its lower bound and the BGS outer slope is poorly constrained, the parameter uncertainties are far from Gaussian. We therefore quote 68\% profile-likelihood intervals for all kSZ-derived quantities: the range each quantity spans over the parameter sets within $\Delta\chi^2\leq1$ of the best fit, inside the fit range. For the ion-to-electron ratios, the ion-column uncertainty enters as an additional, independent term.} The LRG fit is poor ($\chi^2=25.8$ for 6 degrees of freedom) and its two-halo term is consistent with zero, so the detailed radial shape of the inferred electron profile should be interpreted with caution; beyond $R_{200c}$ it is the extrapolated GNFW tail. The fit implies an electron density around LRGs of $n_e\approx2\times10^{-4}\,\mathrm{cm^{-3}}$ at 100\,kpc, falling to $\approx3\times10^{-5}\,\mathrm{cm^{-3}}$ at $R_{200c}$ (Fig.~\ref{fig:ksz}b).

Figure~\ref{fig:ksz}(c) shows the ratio $\langle N_{\rm ion}\rangle/\langle N_e\rangle$. Around LRGs the \MgII\ ratio falls by a factor of $\approx3$, from \KSZmgInner\ at 15--50\,kpc to \KSZmgMid\ at 300--500\,kpc, and is consistent with a constant value beyond (Table~\ref{tab:models}). Inside the virial radius, the \MgII-bearing gas is therefore more centrally concentrated than the electrons. \Boryana{Beyond $\approx1$\,Mpc, however, the electron column is the extrapolated GNFW tail (the two-halo term is consistent with zero), so the outer ratio depends on the assumed profile shape.} \FeII\ follows \MgII\ closely at all radii, and \MgI\ stays at $\approx3$--5\% of \MgII. \Boryana{Around BGS galaxies the outer slope of the gas profile is poorly constrained, but the electron columns within 100\,kpc are determined to within a factor of $\approx1.5$. The BGS \MgII\ ratio at 15--50\,kpc, \KSZmgInnerBGS, is about twice the LRG value, but the difference is only $\approx1.4\sigma$, and the BGS kSZ and absorption samples differ (fourth caveat below).}

Five caveats apply. First, the two probes trace different phases, so a radial trend of the ratio can reflect the
cool-gas fraction, the metallicity or the ionization fraction, which we cannot separate. Second, the linear columns are lower limits for
saturated lines, most strongly at small radii. Third, the ACT beam ($\approx1.6'$, i.e.\ $\approx700$\,kpc at $z=0.7$) does not
resolve the inner LRG halo, so there $N_e$ is an extrapolation of the fitted profile. Fourth, the kSZ and absorption samples come
from different data releases and redshift distributions. The BGS kSZ sample is also brighter than our BGS\_BRIGHT foregrounds.
Fifth, the kSZ amplitude is converted into an optical depth with the linear-theory velocity dispersion, whose $\approx10\%$ uncertainty~\Boryana{\citep{RiedGuachalla2024velrec,Hadzhiyska2024velrec}} rescales all ratios coherently but leaves their radial shape
unchanged.

%% file: fglight.tex
\begin{table}
\caption{\label{tab:fglight}Ca\,\textsc{ii}\,K, Na\,\textsc{i}\,D and the stellar G band [m\AA] in
the innermost bin (15--30\,kpc) for BGS and LRG foregrounds. With galaxy backgrounds the signal is accompanied by
stellar features at $z_{\rm fg}$ and disappears for $\theta>10''$ (foreground light); with QSO backgrounds it is not. Bold: robust detection; $^\dagger$: suggestive (criteria of Sec.~\ref{sec:errors}).}
\centering
\setlength{\tabcolsep}{10pt}\begin{tabular}{lccc}
fg$\rightarrow$bg & Ca\,\textsc{ii}\,K & Na\,\textsc{i}\,D & G band\\ \hline
BGS$\rightarrow$QSO & {\boldmath$82\pm18$} & {\boldmath$66\pm13$} & $-14\pm21$\\
BGS$\rightarrow$BGS & $-33\pm26$ & $29\pm8^{\dagger}$ & $58\pm21$\\
BGS$\rightarrow$LRG & {\boldmath$354\pm62$} & {\boldmath$141\pm13$} & $190\pm55^{\dagger}$\\
BGS$\rightarrow$ELG & {\boldmath$174\pm41$} & {\boldmath$202\pm47$} & $148\pm59$\\
LRG$\rightarrow$QSO & $133\pm53$ & $225\pm131$ & $81\pm73$\\
LRG$\rightarrow$LRG & $421\pm137$ & {\boldmath$401\pm77$} & $262\pm106$\\
LRG$\rightarrow$ELG & $530\pm125$ & {\boldmath$852\pm205$} & $590\pm182$\\
\end{tabular}
\end{table}

%% file: fits.tex
\begin{table}
\centering
\caption{\label{tab:fits}Power-law fits
$\langle N\rangle=N_{100}(r_p/100\,{\rm kpc})^{-\alpha}$ to the
linear-regime mean column densities [cm$^{-2}$] (lower limits for
saturated lines). The fits use bins detected at $>2\sigma$ with centers
between 25\,kpc and $2R_{200c}$. Because the column densities and surface
densities scale linearly with EW, the same slopes apply to the EW
profiles over this range. Uncertainties are inflated by
$\sqrt{\chi^2/{\rm dof}}$ where this exceeds unity.
Table~\ref{tab:models} gives fits over a wider radial range with an
explicit outer component.}
\footnotesize\setlength{\tabcolsep}{10pt}
\begin{tabular}{ccccc}
ion & fg$\rightarrow$bg & $\log N_{100}$ & $\alpha$ & $\chi^2$/dof\\ \hline
Mg\,\textsc{ii} & LRG$\rightarrow$QSO & $12.99\pm0.02$ & $1.03\pm0.04$ & 4.2/3\\
Mg\,\textsc{ii} & LRG$\rightarrow$ELG & $13.00\pm0.03$ & $0.83\pm0.16$ & 0.1/1\\
Fe\,\textsc{ii} & LRG$\rightarrow$QSO & $12.86\pm0.03$ & $1.20\pm0.08$ & 1.9/3\\
Mg\,\textsc{i} & LRG$\rightarrow$QSO & $11.59\pm0.05$ & $1.11\pm0.17$ & 4.7/3\\
Mg\,\textsc{ii} & ELG$\rightarrow$QSO & $12.77\pm0.06$ & $1.63\pm0.18$ & 11.5/2\\
Mg\,\textsc{ii} & ELG$\rightarrow$ELG & $12.59\pm0.21$ & $2.21\pm0.58$ & 3.8/1\\
Fe\,\textsc{ii} & ELG$\rightarrow$QSO & $12.66\pm0.08$ & $1.70\pm0.26$ & 6.6/2\\
Mg\,\textsc{i} & ELG$\rightarrow$QSO & $11.31\pm0.13$ & $1.65\pm0.37$ & 1.4/1\\
C\,\textsc{iv} & ELG$\rightarrow$QSO & $13.98\pm0.04$ & $1.40\pm0.19$ & 0.2/1\\
\end{tabular}
\end{table}

%% file: ew.tex
\begin{table*}
\caption{\label{tab:ew}Mean rest-frame equivalent widths $\langle W_0\rangle$ [m\AA] with jackknife
uncertainties for the principal metal lines. \textbf{Bold}: robust detections (Gaussian-equivalent jackknife S/N$\,\geq3.75$
and line-free-window S/N$\,\geq3$, and, where the control stack itself shows a $\geq3\sigma$ feature, a $\geq3\sigma$ excess over it); $^\dagger$: suggestive ($3\leq$S/N$_{\rm jk}<$3.75 with the same conditions). ``Mg\,\textsc{ii} total'' is the
EW of both doublet lines in one window (used for the significances of galaxy-background detections); the $\lambda2796$
and $\lambda2803$ values come from the joint doublet fit;
C\,\textsc{iv} is the total doublet EW. Dashes mark bins beyond the retrieval radius $r_p^{\max}$ (Table~\ref{tab:pairs}), bins in which less than 80\% of the line window is covered or $K_{\rm eff}<15$, and bins with uncertainties above 0.6\,\AA. The BGS$\rightarrow$QSO values at 100--300\,kpc are from the Mpc-scale stack (Sec.~\ref{sec:res_mpc}).}
\setlength{\tabcolsep}{10pt}\begin{tabular}{cccccccc}
line & fg$\rightarrow$bg & 15--30 & 30--50 & 50--100 & 100--200 & 200--300 & 300--500\\ \hline
Mg\,\textsc{ii} total & LRG$\rightarrow$QSO & {\boldmath$1625\pm241$} & {\boldmath$1186\pm107$} & {\boldmath$711\pm44$} & {\boldmath$311\pm14$} & {\boldmath$191\pm11$} & {\boldmath$110\pm5$}\\
 & LRG$\rightarrow$ELG & {\boldmath$1860\pm240$} & {\boldmath$873\pm119$} & {\boldmath$614\pm62$} & {\boldmath$308\pm28$} & -- & --\\
 & LRG$\rightarrow$LRG & -- & $799\pm440$ & {\boldmath$994\pm206$} & $485\pm124^{\dagger}$ & $162\pm83$ & --\\
 & ELG$\rightarrow$QSO & {\boldmath$1740\pm172$} & {\boldmath$1488\pm126$} & {\boldmath$451\pm41$} & {\boldmath$121\pm14$} & {\boldmath$81\pm9$} & {\boldmath$54\pm5$}\\
 & ELG$\rightarrow$ELG & {\boldmath$1697\pm381$} & {\boldmath$1516\pm197$} & {\boldmath$320\pm66$} & $142\pm37^{\dagger}$ & -- & --\\
 & BGS$\rightarrow$QSO & {\boldmath$2280\pm481$} & {\boldmath$1268\pm159$} & {\boldmath$436\pm53$} & {\boldmath$233\pm27$} & {\boldmath$119\pm22$} & --\\
 & BGS$\rightarrow$ELG & $1742\pm463^{\dagger}$ & {\boldmath$1110\pm221$} & -- & -- & -- & --\\
\hline
Mg\,\textsc{ii}\,$\lambda2796$ & LRG$\rightarrow$QSO & {\boldmath$838\pm113$} & {\boldmath$653\pm59$} & {\boldmath$402\pm23$} & {\boldmath$187\pm8$} & {\boldmath$107\pm6$} & {\boldmath$64\pm3$}\\
 & LRG$\rightarrow$ELG & {\boldmath$1003\pm146$} & {\boldmath$450\pm64$} & {\boldmath$325\pm40$} & {\boldmath$176\pm20$} & -- & --\\
 & LRG$\rightarrow$LRG & -- & -- & $372\pm116$ & $259\pm88$ & $118\pm55$ & --\\
 & ELG$\rightarrow$QSO & {\boldmath$985\pm103$} & {\boldmath$816\pm55$} & {\boldmath$238\pm22$} & {\boldmath$69\pm7$} & {\boldmath$40\pm5$} & {\boldmath$32\pm3$}\\
 & ELG$\rightarrow$ELG & $812\pm128$ & {\boldmath$743\pm91$} & $186\pm35$ & $59\pm56$ & -- & --\\
 & BGS$\rightarrow$QSO & {\boldmath$1241\pm223$} & {\boldmath$696\pm83$} & {\boldmath$256\pm27$} & {\boldmath$136\pm15$} & {\boldmath$55\pm11$} & --\\
 & BGS$\rightarrow$ELG & $980\pm274^{\dagger}$ & {$546 \pm 217$} & -- & -- & -- & --\\
\hline
Mg\,\textsc{ii}\,$\lambda2803$ & LRG$\rightarrow$QSO & {\boldmath$769\pm127$} & {\boldmath$532\pm48$} & {\boldmath$320\pm19$} & {\boldmath$139\pm6$} & {\boldmath$89\pm5$} & {\boldmath$51\pm3$}\\
 & LRG$\rightarrow$ELG & {\boldmath$905\pm153$} & {\boldmath$453\pm78$} & {\boldmath$288\pm30$} & {\boldmath$157\pm19$} & -- & --\\
 & LRG$\rightarrow$LRG & -- & -- & $549\pm150^{\dagger}$ & $142\pm62$ & $114\pm61$ & --\\
 & ELG$\rightarrow$QSO & {\boldmath$817\pm95$} & {\boldmath$649\pm50$} & {\boldmath$183\pm18$} & {\boldmath$55\pm8$} & {\boldmath$36\pm4$} & {\boldmath$24\pm2$}\\
 & ELG$\rightarrow$ELG & $836\pm156$ & {\boldmath$710\pm94$} & $129\pm29$ & $69\pm31$ & -- & --\\
 & BGS$\rightarrow$QSO & $1115\pm251^{\dagger}$ & {\boldmath$533\pm78$} & {\boldmath$192\pm22$} & {\boldmath$104\pm12$} & {\boldmath$61\pm10$} & --\\
 & BGS$\rightarrow$ELG & {$903 \pm 286$} & {\boldmath$528 \pm 119$} & -- & -- & -- & --\\
\hline
Fe\,\textsc{ii}\,$\lambda2600$ & LRG$\rightarrow$QSO & $418\pm98^{\dagger}$ & {\boldmath$319\pm38$} & {\boldmath$155\pm19$} & {\boldmath$73\pm9$} & {\boldmath$40\pm6$} & {\boldmath$17\pm3$}\\
 & LRG$\rightarrow$ELG & $362\pm151$ & $296\pm76$ & $121\pm38$ & $79\pm21^{\dagger}$ & -- & --\\
 & LRG$\rightarrow$LRG & -- & $595\pm402$ & $377\pm144$ & $79\pm83$ & $82\pm77$ & --\\
 & ELG$\rightarrow$QSO & {\boldmath$510\pm96$} & {\boldmath$370\pm52$} & {\boldmath$103\pm15$} & $22\pm7^{\dagger}$ & $21\pm5^{\dagger}$ & $10\pm3^{\dagger}$\\
 & ELG$\rightarrow$ELG & $535\pm203$ & {\boldmath$416\pm82$} & $151\pm42$ & $-8\pm25$ & -- & --\\
 & BGS$\rightarrow$QSO & -- & $456\pm237$ & $125\pm65$ & $9\pm38$ & $41\pm34$ & --\\
\hline
Fe\,\textsc{ii}\,$\lambda2383$ & LRG$\rightarrow$QSO & $485\pm127^{\dagger}$ & {\boldmath$308\pm48$} & {\boldmath$175\pm21$} & {\boldmath$76\pm9$} & {\boldmath$47\pm6$} & {\boldmath$23\pm3$}\\
 & LRG$\rightarrow$ELG & $603\pm229$ & $250\pm94$ & {\boldmath$231\pm42$} & $53\pm29$ & -- & --\\
 & LRG$\rightarrow$LRG & -- & $-289\pm454$ & $532\pm226$ & $123\pm107$ & $19\pm131$ & --\\
 & ELG$\rightarrow$QSO & {\boldmath$513\pm84$} & {\boldmath$375\pm52$} & {\boldmath$104\pm16$} & {\boldmath$32\pm7$} & {\boldmath$23\pm6$} & {\boldmath$13\pm3$}\\
 & ELG$\rightarrow$ELG & $536\pm210$ & $286\pm86^{\dagger}$ & $81\pm42$ & $5\pm22$ & -- & --\\
\hline
Mg\,\textsc{i}\,$\lambda2853$ & LRG$\rightarrow$QSO & $120\pm56$ & {\boldmath$149\pm28$} & {\boldmath$58\pm13$} & {\boldmath$45\pm8$} & $19\pm5^{\dagger}$ & $8\pm3$\\
 & LRG$\rightarrow$ELG & $90\pm185$ & $18\pm68$ & $0\pm39$ & $52\pm20$ & -- & --\\
 & LRG$\rightarrow$LRG & $152\pm443$ & $45\pm285$ & $158\pm124$ & $16\pm58$ & $51\pm97$ & --\\
 & ELG$\rightarrow$QSO & $148\pm54$ & {\boldmath$137\pm27$} & $34\pm11$ & $18\pm7$ & $8\pm5$ & $6\pm2$\\
 & ELG$\rightarrow$ELG & $136\pm224$ & $186\pm99$ & $-43\pm46$ & $13\pm30$ & -- & --\\
 & BGS$\rightarrow$QSO & $288\pm86$ & $121\pm39$ & $66\pm24$ & $30\pm12$ & $4\pm10$ & --\\
\hline
C\,\textsc{iv}\,$\lambda\lambda1548,1551$ & ELG$\rightarrow$QSO & -- & -- & {\boldmath$931\pm127$} & {\boldmath$379\pm60$} & {\boldmath$157\pm32$} & {\boldmath$132\pm17$}\\
 & ELG$\rightarrow$ELG & -- & -- & -- & $827\pm384$ & -- & --\\

\end{tabular}
\end{table*}

%% file: halofits.tex
\begin{table*}
\caption{\label{tab:models}Model fits to the Mpc-scale \MgII\ absorption toward quasars (Sec.~\ref{sec:res_mpc}) and to the kSZ CAP profiles (Sec.~\ref{sec:res_ksz}). Broken power law: smoothly broken power law fitted to the total \MgII\ EW from 15\,kpc to 2\,Mpc, with the $\chi^2$ of a single power law in parentheses. Template at $r_p\geq1$\,Mpc: two-halo template normalized to the bins beyond 1\,Mpc; $r_{1/2}$ is the radius at which it supplies half of the absorption. Joint fit: inner power law $W\propto r_p^{-\alpha}$ plus the template; $r_{\rm eq}$ is the radius at which the two terms are equal. $\mathcal{R}_{\rm 2h}$ is the ratio of the two-halo \MgII\ amplitude around ELGs ($z\approx1.1$) to that around LRGs ($z\approx0.7$), each divided by the halo bias $b$ \citep{Tinker2010} and the projected linear matter correlation integrated over the velocity window. Kinematics: two-component dispersion model of Fig.~\ref{fig:mpc}(c). kSZ: GNFW plus two-halo fits [Eqs.~(\ref{eq:gnfw})--(\ref{eq:twohalo})] to the CAP profiles of Refs.~\citep{KSZBGS2026,KSZLRG2026}, which include the velocity-reconstruction correlation coefficients $r=0.65$ (LRG) and 0.64 (BGS); the last row gives the \MgII-to-electron column ratio at 1--2\,Mpc (two bins combined). Inner slopes differ from Table~\ref{tab:fits} because these fits use the
total Mg\,\textsc{ii} EW from 15\,kpc, include all bins regardless of
significance, and extend to Mpc scales with an explicit outer component
(a break at $r_b$ or a two-halo term), whereas Table~\ref{tab:fits} fits a single power law to $>2\sigma$ bins between 25\,kpc and $2R_{200c}$ ($\approx280$\,kpc for ELGs). The absorption and kinematic $\chi^2$ values use diagonal errors; the kSZ $\chi^2$ values use the full CAP covariance. There are no BGS absorption measurements beyond 300\,kpc. The kSZ uncertainties are 68\% profile-likelihood intervals: the range spanned by the parameter sets with $\Delta\chi^2\leq1$ within the fit range ($0.5\leq\log_{10}C\leq6$, $1\leq\beta_{\rm g}\leq10$, $0\leq A_{\rm 2h}\leq20$).} 
\setlength{\tabcolsep}{10pt}\begin{tabular}{cccc}
model & quantity & LRG & ELG \\
\hline
Broken power law & $r_b$ [Mpc] & $1.0\pm0.5$ & $0.24\pm0.06$ \\
 & $r_b/R_{200c}$ & $2.3\pm1.1$ & $1.7\pm0.5$ \\
 & inner slope & $1.03\pm0.03$ & $1.39\pm0.08$ \\
 & outer slope & $0.3\pm0.6$ & $0.55\pm0.09$ \\
 & $\chi^2$/dof & 10.0/6 (25.2/8) & 30.3/6 (98.5/8) \\
\hline
Template at $r_p\geq1$\,Mpc & $r_{1/2}/R_{200c}$ & 0.8 & 1.5 \\
 & $\mathcal{R}_{\rm 2h}$ (ELG/LRG) & \multicolumn{2}{c}{1.7} \\
\hline
Joint fit & $\alpha$ & $1.08\pm0.06$ & $1.55\pm0.08$ \\
 & $r_{\rm eq}$ [Mpc] & 3.7 & 0.28 \\
 & $r_{\rm eq}/R_{200c}$ & 8.5 & 2.0 \\
 & $\chi^2$/dof & 19.8/7 & 35.9/7 \\
 & $\mathcal{R}_{\rm 2h}$ (ELG/LRG) & \multicolumn{2}{c}{$4.2^{+2.4}_{-1.2}$} \\
\hline
Kinematics & $\sigma_{\rm 1h}$ [km\,s$^{-1}$] & $170\pm7$ & $75\pm6$ \\
 & $\sigma_{\rm 1h}/\sigma_{\rm 1D}$ & 0.54 & 0.60 \\
 & $\sigma_{\rm 2h}$ [km\,s$^{-1}$] & $294\pm7$ & $246\pm7$ \\
 & $\chi^2$/dof & 7.2/7 & 13.4/8 \\
\hline
 & & LRG & BGS \\
\hline
kSZ (GNFW) & $\bar z$ & 0.74 & 0.26 \\
 & $\beta_{\rm g}$ & $2.59^{+0.22}_{-0.21}$ & $2.54^{+1.80}_{-0.74}$ \\
 & $\log_{10}C$ & $2.46\pm0.09$ & $2.13^{+0.30}_{-0.17}$ \\ 
 & $A_{\rm 2h}$ & $0.0^{+0.1}$ & $0.8^{+1.7}_{-0.8}$ \\
 & $\chi^2$/dof & 25.8/6 & 18.6/10 \\
 & $\langle N_{\rm Mg\,II}\rangle/\langle N_e\rangle$ (1--2\,Mpc) & $(2.8^{+1.3}_{-0.9})\times10^{-8}$ & -- \\
\end{tabular}

\end{table*}

%% file: main.bbl
\begin{thebibliography}{}
\makeatletter
\relax
\def\mn@urlcharsother{\let\do\@makeother \do\$\do\&\do\#\do\^\do\_\do\%\do\~}
\def\mn@doi{\begingroup\mn@urlcharsother \@ifnextchar [ {\mn@doi@}
  {\mn@doi@[]}}
\def\mn@doi@[#1]#2{\def\@tempa{#1}\ifx\@tempa\@empty \href
  {http://dx.doi.org/#2} {doi:#2}\else \href {http://dx.doi.org/#2} {#1}\fi
  \endgroup}
\def\mn@eprint#1#2{\mn@eprint@#1:#2::\@nil}
\def\mn@eprint@arXiv#1{\href {http://arxiv.org/abs/#1} {{\tt arXiv:#1}}}
\def\mn@eprint@dblp#1{\href {http://dblp.uni-trier.de/rec/bibtex/#1.xml}
  {dblp:#1}}
\def\mn@eprint@#1:#2:#3:#4\@nil{\def\@tempa {#1}\def\@tempb {#2}\def\@tempc
  {#3}\ifx \@tempc \@empty \let \@tempc \@tempb \let \@tempb \@tempa \fi \ifx
  \@tempb \@empty \def\@tempb {arXiv}\fi \@ifundefined
  {mn@eprint@\@tempb}{\@tempb:\@tempc}{\expandafter \expandafter \csname
  mn@eprint@\@tempb\endcsname \expandafter{\@tempc}}}

\bibitem[\protect\citeauthoryear{{Adame} et~al.,}{{Adame}
  et~al.}{2025}]{DESI2024II}
{Adame} A.~G.,  et~al., 2025, \mn@doi [\jcap] {10.1088/1475-7516/2025/07/017},
  \href {https://scixplorer.org/abs/2025JCAP...07..017A} {2025, 017}

\bibitem[\protect\citeauthoryear{{Amodeo} et~al.,}{{Amodeo}
  et~al.}{2021}]{Amodeo2021}
{Amodeo} S.,  et~al., 2021, \mn@doi [\prd] {10.1103/PhysRevD.103.063514}, \href
  {https://scixplorer.org/abs/2021PhRvD.103f3514A} {103, 063514}

\bibitem[\protect\citeauthoryear{{Anand} \& {Muzahid}}{{Anand} \&
  {Muzahid}}{2026}]{AnandMuzahid2026}
{Anand} A.,  {Muzahid} S.,  2026, \mn@doi [arXiv e-prints]
  {10.48550/arXiv.2609.26794}, \href
  {https://scixplorer.org/abs/2026arXiv260926794A} {p. arXiv:2609.26794}

\bibitem[\protect\citeauthoryear{{Anand}, {Nelson}  \& {Kauffmann}}{{Anand}
  et~al.}{2021}]{Anand2021}
{Anand} A.,  {Nelson} D.,   {Kauffmann} G.,  2021, \mn@doi [\mnras]
  {10.1093/mnras/stab871}, \href
  {https://scixplorer.org/abs/2021MNRAS.504...65A} {504, 65}

\bibitem[\protect\citeauthoryear{{Anand}, {Kauffmann}  \& {Nelson}}{{Anand}
  et~al.}{2022}]{Anand2022}
{Anand} A.,  {Kauffmann} G.,   {Nelson} D.,  2022, \mn@doi [\mnras]
  {10.1093/mnras/stac928}, \href
  {https://scixplorer.org/abs/2022MNRAS.513.3210A} {513, 3210}

\bibitem[\protect\citeauthoryear{{Anand} et~al.,}{{Anand}
  et~al.}{2024}]{Anand2024redrock}
{Anand} A.,  et~al., 2024, \mn@doi [\aj] {10.3847/1538-3881/ad60c2}, \href
  {https://scixplorer.org/abs/2024AJ....168..124A} {168, 124}

\bibitem[\protect\citeauthoryear{{Anand} et~al.,}{{Anand}
  et~al.}{2025}]{Anand2025CIV}
{Anand} A.,  et~al., 2025, \mn@doi [\apj] {10.3847/1538-4357/adef3c}, \href
  {https://scixplorer.org/abs/2025ApJ...990..151A} {990, 151}

\bibitem[\protect\citeauthoryear{{Asplund}, {Grevesse}, {Sauval}  \&
  {Scott}}{{Asplund} et~al.}{2009}]{Asplund2009}
{Asplund} M.,  {Grevesse} N.,  {Sauval} A.~J.,   {Scott} P.,  2009, \mn@doi
  [\araa] {10.1146/annurev.astro.46.060407.145222}, \href
  {https://scixplorer.org/abs/2009ARA&A..47..481A} {47, 481}

\bibitem[\protect\citeauthoryear{{Augustin} et~al.,}{{Augustin}
  et~al.}{2018}]{Augustin2018}
{Augustin} R.,  et~al., 2018, \mn@doi [\mnras] {10.1093/mnras/sty1287}, \href
  {https://scixplorer.org/abs/2018MNRAS.478.3120A} {478, 3120}

\bibitem[\protect\citeauthoryear{{Bailey} et~al.,}{{Bailey}
  et~al.}{2026}]{Bailey_redrock2026}
{Bailey} S.,  et~al., 2026, \mn@doi [arXiv e-prints]
  {10.48550/arXiv.2611.23636}, \href
  {https://scixplorer.org/abs/2026arXiv261123636B} {p. arXiv:2611.23636}

\bibitem[\protect\citeauthoryear{{Barone} et~al.,}{{Barone}
  et~al.}{2024}]{Barone2024}
{Barone} T.~M.,  et~al., 2024, \mn@doi [Communications Physics]
  {10.1038/s42005-024-01778-4}, \href
  {https://scixplorer.org/abs/2024CmPhy...7..286B} {7, 286}

\bibitem[\protect\citeauthoryear{{Bergeron}}{{Bergeron}}{1986}]{Bergeron1986}
{Bergeron} J.,  1986, \aap, \href
  {https://scixplorer.org/abs/1986A&A...155L...8B} {155, L8}

\bibitem[\protect\citeauthoryear{{Bordoloi} et~al.,}{{Bordoloi}
  et~al.}{2011}]{Bordoloi2011}
{Bordoloi} R.,  et~al., 2011, \mn@doi [\apj] {10.1088/0004-637X/743/1/10},
  \href {https://scixplorer.org/abs/2011ApJ...743...10B} {743, 10}

\bibitem[\protect\citeauthoryear{{Bordoloi}, {Lilly}, {Kacprzak}  \&
  {Churchill}}{{Bordoloi} et~al.}{2014}]{Bordoloi2014}
{Bordoloi} R.,  {Lilly} S.~J.,  {Kacprzak} G.~G.,   {Churchill} C.~W.,  2014,
  \mn@doi [\apj] {10.1088/0004-637X/784/2/108}, \href
  {https://scixplorer.org/abs/2014ApJ...784..108B} {784, 108}

\bibitem[\protect\citeauthoryear{{Bouch{\'e}}, {Murphy}, {P{\'e}roux}, {Csabai}
   \& {Wild}}{{Bouch{\'e}} et~al.}{2006}]{Bouche2006}
{Bouch{\'e}} N.,  {Murphy} M.~T.,  {P{\'e}roux} C.,  {Csabai} I.,   {Wild} V.,
  2006, \mn@doi [\mnras] {10.1111/j.1365-2966.2006.10685.x}, \href
  {https://scixplorer.org/abs/2006MNRAS.371..495B} {371, 495}

\bibitem[\protect\citeauthoryear{{Chang} et~al.,}{{Chang}
  et~al.}{2024}]{Chang2024}
{Chang} Y.-L.,  et~al., 2024, \mn@doi [\apj] {10.3847/1538-4357/ad6c44}, \href
  {https://scixplorer.org/abs/2024ApJ...974..191C} {974, 191}

\bibitem[\protect\citeauthoryear{{Chang} et~al.,}{{Chang}
  et~al.}{2026}]{Chang2025}
{Chang} Y.-L.,  et~al., 2026, \mn@doi [\apj] {10.3847/1538-4357/ae96b2}, \href
  {https://scixplorer.org/abs/2026ApJ..1009..121C} {1009, 121}

\bibitem[\protect\citeauthoryear{{Chaussidon} et~al.,}{{Chaussidon}
  et~al.}{2023}]{Chaussidon2023}
{Chaussidon} E.,  et~al., 2023, \mn@doi [\apj] {10.3847/1538-4357/acb3c2},
  \href {https://scixplorer.org/abs/2023ApJ...944..107C} {944, 107}

\bibitem[\protect\citeauthoryear{{Chen}, {Helsby}, {Gauthier}, {Shectman},
  {Thompson}  \& {Tinker}}{{Chen} et~al.}{2010}]{Chen2010}
{Chen} H.-W.,  {Helsby} J.~E.,  {Gauthier} J.-R.,  {Shectman} S.~A.,
  {Thompson} I.~B.,   {Tinker} J.~L.,  2010, \mn@doi [\apj]
  {10.1088/0004-637X/714/2/1521}, \href
  {https://scixplorer.org/abs/2010ApJ...714.1521C} {714, 1521}

\bibitem[\protect\citeauthoryear{{Chen} et~al.,}{{Chen}
  et~al.}{2020}]{ChenY2020}
{Chen} Y.,  et~al., 2020, \mn@doi [\mnras] {10.1093/mnras/staa2808}, \href
  {https://scixplorer.org/abs/2020MNRAS.499.1721C} {499, 1721}

\bibitem[\protect\citeauthoryear{{Chen} et~al.,}{{Chen}
  et~al.}{2025}]{Chen2025DESI}
{Chen} Z.,  et~al., 2025, \mn@doi [\apj] {10.3847/1538-4357/ada942}, \href
  {https://scixplorer.org/abs/2025ApJ...981...81C} {981, 81}

\bibitem[\protect\citeauthoryear{{DESI Collaboration} et~al.,}{{DESI
  Collaboration} et~al.}{2016a}]{DESI2016a}
{DESI Collaboration} et~al., 2016a, \mn@doi [arXiv e-prints]
  {10.48550/arXiv.1611.00036}, \href
  {https://scixplorer.org/abs/2016arXiv161100036D} {p. arXiv:1611.00036}

\bibitem[\protect\citeauthoryear{{DESI Collaboration} et~al.,}{{DESI
  Collaboration} et~al.}{2016b}]{DESI2016b}
{DESI Collaboration} et~al., 2016b, \mn@doi [arXiv e-prints]
  {10.48550/arXiv.1611.00037}, \href
  {https://scixplorer.org/abs/2016arXiv161100037D} {p. arXiv:1611.00037}

\bibitem[\protect\citeauthoryear{{DESI Collaboration} et~al.,}{{DESI
  Collaboration} et~al.}{2022}]{DESI2022}
{DESI Collaboration} et~al., 2022, \mn@doi [\aj] {10.3847/1538-3881/ac882b},
  \href {https://scixplorer.org/abs/2022AJ....164..207D} {164, 207}

\bibitem[\protect\citeauthoryear{{DESI Collaboration} et~al.,}{{DESI
  Collaboration} et~al.}{2024a}]{DESISV2024}
{DESI Collaboration} et~al., 2024a, \mn@doi [\aj] {10.3847/1538-3881/ad0b08},
  \href {https://scixplorer.org/abs/2024AJ....167...62D} {167, 62}

\bibitem[\protect\citeauthoryear{{DESI Collaboration} et~al.,}{{DESI
  Collaboration} et~al.}{2024b}]{DESIEDR}
{DESI Collaboration} et~al., 2024b, \mn@doi [\aj] {10.3847/1538-3881/ad3217},
  \href {https://scixplorer.org/abs/2024AJ....168...58D} {168, 58}

\bibitem[\protect\citeauthoryear{{DESI Collaboration} et~al.,}{{DESI
  Collaboration} et~al.}{2026}]{DESIDR1}
{DESI Collaboration} et~al., 2026, \mn@doi [\aj] {10.3847/1538-3881/ae4c43},
  \href {https://scixplorer.org/abs/2026AJ....171..285D} {171, 285}

\bibitem[\protect\citeauthoryear{{Diamond-Stanic}, {Coil}, {Moustakas},
  {Tremonti}, {Sell}, {Mendez}, {Hickox}  \& {Rudnick}}{{Diamond-Stanic}
  et~al.}{2016}]{DiamondStanic2016}
{Diamond-Stanic} A.~M.,  {Coil} A.~L.,  {Moustakas} J.,  {Tremonti} C.~A.,
  {Sell} P.~H.,  {Mendez} A.~J.,  {Hickox} R.~C.,   {Rudnick} G.~H.,  2016,
  \mn@doi [\apj] {10.3847/0004-637X/824/1/24}, \href
  {https://scixplorer.org/abs/2016ApJ...824...24D} {824, 24}

\bibitem[\protect\citeauthoryear{{Diemer}}{{Diemer}}{2018}]{Diemer2018colossus}
{Diemer} B.,  2018, \mn@doi [\apjs] {10.3847/1538-4365/aaee8c}, \href
  {https://scixplorer.org/abs/2018ApJS..239...35D} {239, 35}

\bibitem[\protect\citeauthoryear{{Diemer} \& {Kravtsov}}{{Diemer} \&
  {Kravtsov}}{2014}]{DiemerKravtsov2014}
{Diemer} B.,  {Kravtsov} A.~V.,  2014, \mn@doi [\apj]
  {10.1088/0004-637X/789/1/1}, \href
  {https://scixplorer.org/abs/2014ApJ...789....1D} {789, 1}

\bibitem[\protect\citeauthoryear{{Dutta} et~al.,}{{Dutta}
  et~al.}{2023}]{Dutta2023}
{Dutta} R.,  et~al., 2023, \mn@doi [\mnras] {10.1093/mnras/stad1002}, \href
  {https://scixplorer.org/abs/2023MNRAS.522..535D} {522, 535}

\bibitem[\protect\citeauthoryear{{Eisenstein} \& {Hu}}{{Eisenstein} \&
  {Hu}}{1998}]{EisensteinHu1998}
{Eisenstein} D.~J.,  {Hu} W.,  1998, \mn@doi [\apj] {10.1086/305424}, \href
  {https://scixplorer.org/abs/1998ApJ...496..605E} {496, 605}

\bibitem[\protect\citeauthoryear{{Ganguly} \& {Alam}}{{Ganguly} \&
  {Alam}}{2026}]{Ganguly2026}
{Ganguly} A.,  {Alam} S.,  2026, \mn@doi [arXiv e-prints]
  {10.48550/arXiv.2609.16547}, \href
  {https://scixplorer.org/abs/2026arXiv260916547G} {p. arXiv:2609.16547}

\bibitem[\protect\citeauthoryear{{Gauthier}, {Chen}  \& {Tinker}}{{Gauthier}
  et~al.}{2009}]{Gauthier2009}
{Gauthier} J.-R.,  {Chen} H.-W.,   {Tinker} J.~L.,  2009, \mn@doi [\apj]
  {10.1088/0004-637X/702/1/50}, \href
  {https://scixplorer.org/abs/2009ApJ...702...50G} {702, 50}

\bibitem[\protect\citeauthoryear{{Guo} et~al.,}{{Guo}
  et~al.}{2026}]{MEGAFLOW14}
{Guo} Y.,  et~al., 2026, \mn@doi [arXiv e-prints] {10.48550/arXiv.2606.11089},
  \href {https://scixplorer.org/abs/2026arXiv260611089G} {p. arXiv:2606.11089}

\bibitem[\protect\citeauthoryear{{Guy} et~al.,}{{Guy} et~al.}{2023}]{Guy2023}
{Guy} J.,  et~al., 2023, \mn@doi [\aj] {10.3847/1538-3881/acb212}, \href
  {https://scixplorer.org/abs/2023AJ....165..144G} {165, 144}

\bibitem[\protect\citeauthoryear{{Hadzhiyska}, {Ferraro}, {Ried Guachalla}  \&
  {Schaan}}{{Hadzhiyska} et~al.}{2024}]{Hadzhiyska2024velrec}
{Hadzhiyska} B.,  {Ferraro} S.,  {Ried Guachalla} B.,   {Schaan} E.,  2024,
  \mn@doi [\prd] {10.1103/PhysRevD.109.103534}, \href
  {https://scixplorer.org/abs/2024PhRvD.109j3534H} {109, 103534}

\bibitem[\protect\citeauthoryear{{Hadzhiyska}, {Ferraro}, {Farren}, {Sailer}
  \& {Zhou}}{{Hadzhiyska} et~al.}{2025}]{Hadzhiyska2025baryons}
{Hadzhiyska} B.,  {Ferraro} S.,  {Farren} G.~S.,  {Sailer} N.,   {Zhou} R.,
  2025, \mn@doi [\prd] {10.1103/mdhz-fgj8}, \href
  {https://scixplorer.org/abs/2025PhRvD.112l3507H} {112, 123507}

\bibitem[\protect\citeauthoryear{{Hadzhiyska} et~al.,}{{Hadzhiyska}
  et~al.}{2026}]{KSZBGS2026}
{Hadzhiyska} B.,  et~al., 2026, \mn@doi [\prd] {10.1103/g381-bz2j}, \href
  {https://scixplorer.org/abs/2026PhRvD.114h3541H} {114, 083541}

\bibitem[\protect\citeauthoryear{{Hahn} et~al.,}{{Hahn}
  et~al.}{2023}]{Hahn2023}
{Hahn} C.,  et~al., 2023, \mn@doi [\aj] {10.3847/1538-3881/accff8}, \href
  {https://scixplorer.org/abs/2023AJ....165..253H} {165, 253}

\bibitem[\protect\citeauthoryear{{Herrera-Alcantar} et~al.,}{{Herrera-Alcantar}
  et~al.}{2025}]{HerreraAlcantar2025}
{Herrera-Alcantar} H.~K.,  et~al., 2025, \mn@doi [\jcap]
  {10.1088/1475-7516/2025/12/053}, \href
  {https://scixplorer.org/abs/2025JCAP...12..053H} {2025, 053}

\bibitem[\protect\citeauthoryear{Hotinli}{Hotinli}{2026}]{HotinliInPrep}
Hotinli S.~C.,  2026, Absorption line measurements from {DESI DR1}

\bibitem[\protect\citeauthoryear{{Huang}, {Chen}, {Johnson}  \&
  {Weiner}}{{Huang} et~al.}{2016}]{Huang2016}
{Huang} Y.-H.,  {Chen} H.-W.,  {Johnson} S.~D.,   {Weiner} B.~J.,  2016,
  \mn@doi [\mnras] {10.1093/mnras/stv2327}, \href
  {https://scixplorer.org/abs/2016MNRAS.455.1713H} {455, 1713}

\bibitem[\protect\citeauthoryear{{Kauffmann}, {Nelson}, {M{\'e}nard}  \&
  {Zhu}}{{Kauffmann} et~al.}{2017}]{Kauffmann2017}
{Kauffmann} G.,  {Nelson} D.,  {M{\'e}nard} B.,   {Zhu} G.,  2017, \mn@doi
  [\mnras] {10.1093/mnras/stx639}, \href
  {https://scixplorer.org/abs/2017MNRAS.468.3737K} {468, 3737}

\bibitem[\protect\citeauthoryear{{Kong} et~al.,}{{Kong}
  et~al.}{2026}]{Kong2026}
{Kong} W.,  et~al., 2026, \mn@doi [\apj] {10.3847/1538-4357/ae80b0}, \href
  {https://scixplorer.org/abs/2026ApJ..1006...49K} {1006, 49}

\bibitem[\protect\citeauthoryear{{Lan}}{{Lan}}{2020}]{Lan2020}
{Lan} T.-W.,  2020, \mn@doi [\apj] {10.3847/1538-4357/ab989a}, \href
  {https://scixplorer.org/abs/2020ApJ...897...97L} {897, 97}

\bibitem[\protect\citeauthoryear{{Lan} \& {Mo}}{{Lan} \&
  {Mo}}{2018}]{LanMo2018}
{Lan} T.-W.,  {Mo} H.,  2018, \mn@doi [\apj] {10.3847/1538-4357/aadc08}, \href
  {https://scixplorer.org/abs/2018ApJ...866...36L} {866, 36}

\bibitem[\protect\citeauthoryear{{Lan} et~al.,}{{Lan} et~al.}{2026}]{Lan2025}
{Lan} T.-W.,  et~al., 2026, \mn@doi [\apj] {10.3847/1538-4357/aeb118}, \href
  {https://scixplorer.org/abs/2026ApJ..1012...55L} {1012, 55}

\bibitem[\protect\citeauthoryear{{Lee} et~al.,}{{Lee}
  et~al.}{2014}]{Lee2014CLAMATO}
{Lee} K.-G.,  et~al., 2014, \mn@doi [\apjl] {10.1088/2041-8205/795/1/L12},
  \href {https://scixplorer.org/abs/2014ApJ...795L..12L} {795, L12}

\bibitem[\protect\citeauthoryear{{Li}, {Lu}, {Huang}  \& {Chen}}{{Li}
  et~al.}{2025}]{LiJ2025}
{Li} J.,  {Lu} R.-J.,  {Huang} W.-R.,   {Chen} Z.-F.,  2025, \mn@doi [\aap]
  {10.1051/0004-6361/202554887}, \href
  {https://scixplorer.org/abs/2025A&A...701A...1L} {701, A1}

\bibitem[\protect\citeauthoryear{{Lopez} et~al.,}{{Lopez}
  et~al.}{2018}]{Lopez2018}
{Lopez} S.,  et~al., 2018, \mn@doi [\nat] {10.1038/nature25436}, \href
  {https://scixplorer.org/abs/2018Natur.554..493L} {554, 493}

\bibitem[\protect\citeauthoryear{{Lundgren} et~al.,}{{Lundgren}
  et~al.}{2009}]{Lundgren2009}
{Lundgren} B.~F.,  et~al., 2009, \mn@doi [\apj] {10.1088/0004-637X/698/1/819},
  \href {https://scixplorer.org/abs/2009ApJ...698..819L} {698, 819}

\bibitem[\protect\citeauthoryear{{M{\'e}nard}, {Wild}, {Nestor}, {Quider},
  {Zibetti}, {Rao}  \& {Turnshek}}{{M{\'e}nard} et~al.}{2011}]{Menard2011}
{M{\'e}nard} B.,  {Wild} V.,  {Nestor} D.,  {Quider} A.,  {Zibetti} S.,  {Rao}
  S.,   {Turnshek} D.,  2011, \mn@doi [\mnras]
  {10.1111/j.1365-2966.2011.18227.x}, \href
  {https://scixplorer.org/abs/2011MNRAS.417..801M} {417, 801}

\bibitem[\protect\citeauthoryear{{M{\'e}ndez-Hern{\'a}ndez}
  et~al.,}{{M{\'e}ndez-Hern{\'a}ndez} et~al.}{2022}]{MendezHernandez2022}
{M{\'e}ndez-Hern{\'a}ndez} H.,  et~al., 2022, \mn@doi [\aap]
  {10.1051/0004-6361/202142553}, \href
  {https://scixplorer.org/abs/2022A&A...666A..56M} {666, A56}

\bibitem[\protect\citeauthoryear{{Miller} et~al.,}{{Miller}
  et~al.}{2024}]{Miller2024}
{Miller} T.~N.,  et~al., 2024, \mn@doi [\aj] {10.3847/1538-3881/ad45fe}, \href
  {https://scixplorer.org/abs/2024AJ....168...95M} {168, 95}

\bibitem[\protect\citeauthoryear{{Mirza Khanlari} et~al.,}{{Mirza Khanlari}
  et~al.}{2025}]{MirzaKhanlari2025}
{Mirza Khanlari} M.,  et~al., 2025, \mn@doi [\apj] {10.3847/1538-4357/adf10e},
  \href {https://scixplorer.org/abs/2025ApJ...989..169K} {989, 169}

\bibitem[\protect\citeauthoryear{{More}, {Diemer}  \& {Kravtsov}}{{More}
  et~al.}{2015}]{More2015}
{More} S.,  {Diemer} B.,   {Kravtsov} A.~V.,  2015, \mn@doi [\apj]
  {10.1088/0004-637X/810/1/36}, \href
  {https://scixplorer.org/abs/2015ApJ...810...36M} {810, 36}

\bibitem[\protect\citeauthoryear{{Morton}}{{Morton}}{2003}]{Morton2003}
{Morton} D.~C.,  2003, \mn@doi [\apjs] {10.1086/377639}, \href
  {https://scixplorer.org/abs/2003ApJS..149..205M} {149, 205}

\bibitem[\protect\citeauthoryear{{Moustakas}, {Buhler}, {Scholte}, {Dey}  \&
  {Khederlarian}}{{Moustakas} et~al.}{2023}]{Moustakas_fastspecfit}
{Moustakas} J.,  {Buhler} J.,  {Scholte} D.,  {Dey} B.,   {Khederlarian} A.,
  2023, {FastSpecFit: Fast spectral synthesis and emission-line fitting of DESI
  spectra}, Astrophysics Source Code Library, record ascl:2308.005 (\mn@eprint
  {ascl} {2308.005})

\bibitem[\protect\citeauthoryear{{Moustakas} et~al.,}{{Moustakas}
  et~al.}{2026}]{Moustakas_fastspecfit2026}
{Moustakas} J.,  et~al., 2026, \mn@doi [arXiv e-prints]
  {10.48550/arXiv.2611.22914}, \href
  {https://scixplorer.org/abs/2026arXiv261122914M} {p. arXiv:2611.22914}

\bibitem[\protect\citeauthoryear{{Myers} et~al.,}{{Myers}
  et~al.}{2023}]{Myers2023}
{Myers} A.~D.,  et~al., 2023, \mn@doi [\aj] {10.3847/1538-3881/aca5f9}, \href
  {https://scixplorer.org/abs/2023AJ....165...50M} {165, 50}

\bibitem[\protect\citeauthoryear{{Napolitano} et~al.,}{{Napolitano}
  et~al.}{2023}]{Napolitano2023}
{Napolitano} L.,  et~al., 2023, \mn@doi [\aj] {10.3847/1538-3881/ace62c}, \href
  {https://scixplorer.org/abs/2023AJ....166...99N} {166, 99}

\bibitem[\protect\citeauthoryear{{Nelson} et~al.,}{{Nelson}
  et~al.}{2020}]{Nelson2020}
{Nelson} D.,  et~al., 2020, \mn@doi [\mnras] {10.1093/mnras/staa2419}, \href
  {https://scixplorer.org/abs/2020MNRAS.498.2391N} {498, 2391}

\bibitem[\protect\citeauthoryear{{Newman} et~al.,}{{Newman}
  et~al.}{2020}]{Newman2020LATIS}
{Newman} A.~B.,  et~al., 2020, \mn@doi [\apj] {10.3847/1538-4357/ab75ee}, \href
  {https://scixplorer.org/abs/2020ApJ...891..147N} {891, 147}

\bibitem[\protect\citeauthoryear{{Ng} et~al.,}{{Ng} et~al.}{2025}]{Ng2025}
{Ng} Y.~V.,  et~al., 2025, \mn@doi [\apj] {10.3847/1538-4357/ae0613}, \href
  {https://scixplorer.org/abs/2025ApJ...993...92N} {993, 92}

\bibitem[\protect\citeauthoryear{{Nielsen}, {Churchill}  \&
  {Kacprzak}}{{Nielsen} et~al.}{2013}]{Nielsen2013}
{Nielsen} N.~M.,  {Churchill} C.~W.,   {Kacprzak} G.~G.,  2013, \mn@doi [\apj]
  {10.1088/0004-637X/776/2/115}, \href
  {https://scixplorer.org/abs/2013ApJ...776..115N} {776, 115}

\bibitem[\protect\citeauthoryear{{Nielsen}, {Churchill}, {Kacprzak}, {Murphy}
  \& {Evans}}{{Nielsen} et~al.}{2015}]{Nielsen2015}
{Nielsen} N.~M.,  {Churchill} C.~W.,  {Kacprzak} G.~G.,  {Murphy} M.~T.,
  {Evans} J.~L.,  2015, \mn@doi [\apj] {10.1088/0004-637X/812/1/83}, \href
  {https://scixplorer.org/abs/2015ApJ...812...83N} {812, 83}

\bibitem[\protect\citeauthoryear{{P{\'e}rez-R{\`a}fols}, {Miralda-Escud{\'e}},
  {Lundgren}, {Ge}, {Petitjean}, {Schneider}, {York}  \&
  {Weaver}}{{P{\'e}rez-R{\`a}fols} et~al.}{2015}]{PerezRafols2015}
{P{\'e}rez-R{\`a}fols} I.,  {Miralda-Escud{\'e}} J.,  {Lundgren} B.,  {Ge} J.,
  {Petitjean} P.,  {Schneider} D.~P.,  {York} D.~G.,   {Weaver} B.~A.,  2015,
  \mn@doi [\mnras] {10.1093/mnras/stu2645}, \href
  {https://scixplorer.org/abs/2015MNRAS.447.2784P} {447, 2784}

\bibitem[\protect\citeauthoryear{{P{\'e}roux} \& {Howk}}{{P{\'e}roux} \&
  {Howk}}{2020}]{PerouxHowk2020}
{P{\'e}roux} C.,  {Howk} J.~C.,  2020, \mn@doi [\araa]
  {10.1146/annurev-astro-021820-120014}, \href
  {https://scixplorer.org/abs/2020ARA&A..58..363P} {58, 363}

\bibitem[\protect\citeauthoryear{{Planck Collaboration} et~al.,}{{Planck
  Collaboration} et~al.}{2020}]{Planck2018}
{Planck Collaboration} et~al., 2020, \mn@doi [\aap]
  {10.1051/0004-6361/201833910}, \href
  {https://scixplorer.org/abs/2020A&A...641A...6P} {641, A6}

\bibitem[\protect\citeauthoryear{{Poppett} et~al.,}{{Poppett}
  et~al.}{2024}]{Poppett2024}
{Poppett} C.,  et~al., 2024, \mn@doi [\aj] {10.3847/1538-3881/ad76a4}, \href
  {https://scixplorer.org/abs/2024AJ....168..245P} {168, 245}

\bibitem[\protect\citeauthoryear{{Prusinski}, {Steidel}  \& {Chen}}{{Prusinski}
  et~al.}{2025}]{Prusinski2025}
{Prusinski} N.~Z.,  {Steidel} C.~C.,   {Chen} Y.,  2025, \mn@doi [\apj]
  {10.3847/1538-4357/ae0921}, \href
  {https://scixplorer.org/abs/2025ApJ...994...85P} {994, 85}

\bibitem[\protect\citeauthoryear{{Qu} et~al.,}{{Qu} et~al.}{2026}]{KSZLRG2026}
{Qu} F.~J.,  et~al., 2026, \mn@doi [\prd] {10.1103/wt8f-ftbt}, \href
  {https://scixplorer.org/abs/2026PhRvD.114h3540Q} {114, 083540}

\bibitem[\protect\citeauthoryear{{Raichoor} et~al.,}{{Raichoor}
  et~al.}{2023}]{Raichoor2023}
{Raichoor} A.,  et~al., 2023, \mn@doi [\aj] {10.3847/1538-3881/acb213}, \href
  {https://scixplorer.org/abs/2023AJ....165..126R} {165, 126}

\bibitem[\protect\citeauthoryear{{Ried Guachalla}, {Schaan}, {Hadzhiyska}  \&
  {Ferraro}}{{Ried Guachalla} et~al.}{2024}]{RiedGuachalla2024velrec}
{Ried Guachalla} B.,  {Schaan} E.,  {Hadzhiyska} B.,   {Ferraro} S.,  2024,
  \mn@doi [\prd] {10.1103/PhysRevD.109.103533}, \href
  {https://scixplorer.org/abs/2024PhRvD.109j3533R} {109, 103533}

\bibitem[\protect\citeauthoryear{{Ried Guachalla} et~al.,}{{Ried Guachalla}
  et~al.}{2025}]{RiedGuachalla2025}
{Ried Guachalla} B.,  et~al., 2025, \mn@doi [\prd] {10.1103/lqbj-wcqj}, \href
  {https://scixplorer.org/abs/2025PhRvD.112j3512R} {112, 103512}

\bibitem[\protect\citeauthoryear{{Ross} et~al.,}{{Ross}
  et~al.}{2025}]{Ross2025}
{Ross} A.~J.,  et~al., 2025, \mn@doi [\jcap] {10.1088/1475-7516/2025/01/125},
  \href {https://scixplorer.org/abs/2025JCAP...01..125R} {2025, 125}

\bibitem[\protect\citeauthoryear{{Rubin}, {Prochaska}, {Koo}, {Phillips}  \&
  {Weiner}}{{Rubin} et~al.}{2010}]{Rubin2010}
{Rubin} K. H.~R.,  {Prochaska} J.~X.,  {Koo} D.~C.,  {Phillips} A.~C.,
  {Weiner} B.~J.,  2010, \mn@doi [\apj] {10.1088/0004-637X/712/1/574}, \href
  {https://scixplorer.org/abs/2010ApJ...712..574R} {712, 574}

\bibitem[\protect\citeauthoryear{{Rubin}, {Diamond-Stanic}, {Coil}, {Crighton}
  \& {Moustakas}}{{Rubin} et~al.}{2018a}]{Rubin2018}
{Rubin} K. H.~R.,  {Diamond-Stanic} A.~M.,  {Coil} A.~L.,  {Crighton} N. H.~M.,
    {Moustakas} J.,  2018a, \mn@doi [\apj] {10.3847/1538-4357/aa9792}, \href
  {https://scixplorer.org/abs/2018ApJ...853...95R} {853, 95}

\bibitem[\protect\citeauthoryear{{Rubin}, {Diamond-Stanic}, {Coil}, {Crighton}
  \& {Stewart}}{{Rubin} et~al.}{2018b}]{Rubin2018b}
{Rubin} K. H.~R.,  {Diamond-Stanic} A.~M.,  {Coil} A.~L.,  {Crighton} N. H.~M.,
    {Stewart} K.~R.,  2018b, \mn@doi [\apj] {10.3847/1538-4357/aad566}, \href
  {https://scixplorer.org/abs/2018ApJ...868..142R} {868, 142}

\bibitem[\protect\citeauthoryear{{Santo}, {Fumagalli}, {Chang}, {Gronke},
  {Dutta}, {Fossati}, {Revalski}  \& {Rafelski}}{{Santo}
  et~al.}{2026}]{Santo2026}
{Santo} E.,  {Fumagalli} M.,  {Chang} S.-J.,  {Gronke} M.,  {Dutta} R.,
  {Fossati} M.,  {Revalski} M.,   {Rafelski} M.,  2026, \mn@doi [\aap]
  {10.1051/0004-6361/202556487}, \href
  {https://scixplorer.org/abs/2026A&A...707A.359S} {707, A359}

\bibitem[\protect\citeauthoryear{{Schlafly} et~al.,}{{Schlafly}
  et~al.}{2023}]{Schlafly2023}
{Schlafly} E.~F.,  et~al., 2023, \mn@doi [\aj] {10.3847/1538-3881/ad0832},
  \href {https://scixplorer.org/abs/2023AJ....166..259S} {166, 259}

\bibitem[\protect\citeauthoryear{{Silber} et~al.,}{{Silber}
  et~al.}{2023}]{Silber2023}
{Silber} J.~H.,  et~al., 2023, \mn@doi [\aj] {10.3847/1538-3881/ac9ab1}, \href
  {https://scixplorer.org/abs/2023AJ....165....9S} {165, 9}

\bibitem[\protect\citeauthoryear{{Steidel}, {Dickinson}  \&
  {Persson}}{{Steidel} et~al.}{1994}]{Steidel1994}
{Steidel} C.~C.,  {Dickinson} M.,   {Persson} S.~E.,  1994, \mn@doi [\apjl]
  {10.1086/187686}, \href {https://scixplorer.org/abs/1994ApJ...437L..75S}
  {437, L75}

\bibitem[\protect\citeauthoryear{{Steidel}, {Erb}, {Shapley}, {Pettini},
  {Reddy}, {Bogosavljevi{\'c}}, {Rudie}  \& {Rakic}}{{Steidel}
  et~al.}{2010}]{Steidel2010}
{Steidel} C.~C.,  {Erb} D.~K.,  {Shapley} A.~E.,  {Pettini} M.,  {Reddy} N.,
  {Bogosavljevi{\'c}} M.,  {Rudie} G.~C.,   {Rakic} O.,  2010, \mn@doi [\apj]
  {10.1088/0004-637X/717/1/289}, \href
  {https://scixplorer.org/abs/2010ApJ...717..289S} {717, 289}

\bibitem[\protect\citeauthoryear{{Tinker}, {Robertson}, {Kravtsov}, {Klypin},
  {Warren}, {Yepes}  \& {Gottl{\"o}ber}}{{Tinker} et~al.}{2010}]{Tinker2010}
{Tinker} J.~L.,  {Robertson} B.~E.,  {Kravtsov} A.~V.,  {Klypin} A.,  {Warren}
  M.~S.,  {Yepes} G.,   {Gottl{\"o}ber} S.,  2010, \mn@doi [\apj]
  {10.1088/0004-637X/724/2/878}, \href
  {https://scixplorer.org/abs/2010ApJ...724..878T} {724, 878}

\bibitem[\protect\citeauthoryear{{Tumlinson}, {Peeples}  \& {Werk}}{{Tumlinson}
  et~al.}{2017}]{Tumlinson2017}
{Tumlinson} J.,  {Peeples} M.~S.,   {Werk} J.~K.,  2017, \mn@doi [\araa]
  {10.1146/annurev-astro-091916-055240}, \href
  {https://scixplorer.org/abs/2017ARA&A..55..389T} {55, 389}

\bibitem[\protect\citeauthoryear{{Wang} et~al.,}{{Wang}
  et~al.}{2024}]{Wang2024DM}
{Wang} H.,  et~al., 2024, \mn@doi [\prd] {10.1103/PhysRevD.110.103007}, \href
  {https://scixplorer.org/abs/2024PhRvD.110j3007W} {110, 103007}

\bibitem[\protect\citeauthoryear{{Werk} et~al.,}{{Werk}
  et~al.}{2014}]{Werk2014}
{Werk} J.~K.,  et~al., 2014, \mn@doi [\apj] {10.1088/0004-637X/792/1/8}, \href
  {https://scixplorer.org/abs/2014ApJ...792....8W} {792, 8}

\bibitem[\protect\citeauthoryear{{Wu} \& {Li}}{{Wu} \& {Li}}{2026}]{WuLi2026}
{Wu} X.,  {Li} C.,  2026, \mn@doi [arXiv e-prints] {10.48550/arXiv.2607.24071},
  \href {https://scixplorer.org/abs/2026arXiv260724071W} {p. arXiv:2607.24071}

\bibitem[\protect\citeauthoryear{{Wu} et~al.,}{{Wu} et~al.}{2025}]{Wu2025}
{Wu} X.,  et~al., 2025, \mn@doi [\apj] {10.3847/1538-4357/adb28a}, \href
  {https://scixplorer.org/abs/2025ApJ...983..186W} {983, 186}

\bibitem[\protect\citeauthoryear{{Yu} et~al.,}{{Yu} et~al.}{2024}]{Yu_SHAM2024}
{Yu} J.,  et~al., 2024, \mn@doi [\mnras] {10.1093/mnras/stad3559}, \href
  {https://scixplorer.org/abs/2024MNRAS.527.6950Y} {527, 6950}

\bibitem[\protect\citeauthoryear{{Zhang}, {Zaritsky}, {Zhu}, {M{\'e}nard}  \&
  {Hogg}}{{Zhang} et~al.}{2016}]{Zhang2016Halpha}
{Zhang} H.,  {Zaritsky} D.,  {Zhu} G.,  {M{\'e}nard} B.,   {Hogg} D.~W.,  2016,
  \mn@doi [\apj] {10.3847/1538-4357/833/2/276}, \href
  {https://scixplorer.org/abs/2016ApJ...833..276Z} {833, 276}

\bibitem[\protect\citeauthoryear{{Zhou} et~al.,}{{Zhou}
  et~al.}{2023}]{Zhou2023}
{Zhou} R.,  et~al., 2023, \mn@doi [\aj] {10.3847/1538-3881/aca5fb}, \href
  {https://scixplorer.org/abs/2023AJ....165...58Z} {165, 58}

\bibitem[\protect\citeauthoryear{{Zhu} \& {M{\'e}nard}}{{Zhu} \&
  {M{\'e}nard}}{2013a}]{ZhuMenard2013b}
{Zhu} G.,  {M{\'e}nard} B.,  2013a, \mn@doi [\apj]
  {10.1088/0004-637X/770/2/130}, \href
  {https://scixplorer.org/abs/2013ApJ...770..130Z} {770, 130}

\bibitem[\protect\citeauthoryear{{Zhu} \& {M{\'e}nard}}{{Zhu} \&
  {M{\'e}nard}}{2013b}]{ZhuMenard2013}
{Zhu} G.,  {M{\'e}nard} B.,  2013b, \mn@doi [\apj]
  {10.1088/0004-637X/773/1/16}, \href
  {https://scixplorer.org/abs/2013ApJ...773...16Z} {773, 16}

\bibitem[\protect\citeauthoryear{{Zhu} et~al.,}{{Zhu} et~al.}{2014}]{Zhu2014}
{Zhu} G.,  et~al., 2014, \mn@doi [\mnras] {10.1093/mnras/stu186}, \href
  {https://scixplorer.org/abs/2014MNRAS.439.3139Z} {439, 3139}

\bibitem[\protect\citeauthoryear{{Zhu} et~al.,}{{Zhu} et~al.}{2026}]{ZhuR2026}
{Zhu} R.,  et~al., 2026, \mn@doi [\apjl] {10.3847/2041-8213/ae8012}, \href
  {https://scixplorer.org/abs/2026ApJ..1005L..45Z} {1005, L45}

\bibitem[\protect\citeauthoryear{{Zou} et~al.,}{{Zou} et~al.}{2024}]{Zou2024}
{Zou} S.,  et~al., 2024, \mn@doi [\apj] {10.3847/1538-4357/ad09b2}, \href
  {https://scixplorer.org/abs/2024ApJ...960...34Z} {960, 34}

\bibitem[\protect\citeauthoryear{{Zu}}{{Zu}}{2021}]{Zu2021}
{Zu} Y.,  2021, \mn@doi [\mnras] {10.1093/mnras/stab1752}, \href
  {https://scixplorer.org/abs/2021MNRAS.506..115Z} {506, 115}

\makeatother
\end{thebibliography}
